\documentclass[12pt]{article}

\usepackage[a4paper,margin=1in]{geometry}
\usepackage{setspace}
\usepackage{amsmath,amssymb,amsfonts}
\usepackage{graphicx}
\usepackage{booktabs}
\usepackage{threeparttable}
\usepackage{natbib}
\usepackage{caption}
\usepackage{subcaption}
\usepackage{float}
\usepackage{hyperref}
\usepackage{array}
\usepackage{rotating}
\usepackage{adjustbox}
\usepackage{multirow}
\usepackage{appendix}
\usepackage{bbm}
\usepackage{hyperref}
\hypersetup{
    colorlinks=true,
    citecolor=blue,
    linkcolor=blue,
    filecolor=magenta,      
    urlcolor=blue,
    breaklinks=true,
    pdftitle={AI, disagreement},
}
\usepackage{titlesec}
\usepackage{longtable}
\usepackage{amsthm}
\newtheorem{hypothesis}{Hypothesis}

\titleformat{\section}
  {\normalfont\bfseries\fontsize{14}{16}\selectfont}
  {\thesection}{1em}{}

\titleformat{\subsection}
  {\normalfont\bfseries\fontsize{12.5}{15}\selectfont}
  {\thesubsection}{1em}{}

\titleformat{\subsubsection}
  {\normalfont\bfseries\fontsize{12}{14}\selectfont}
  {\thesubsubsection}{1em}{}

\title{Sycophancy or Information Extraction? Evidence from Real-world Human–GAI Interactions\thanks{%
Xiumin Martin can be reached at xmartin@wustl.edu, Yalin Song at songyl@sem.tsinghua.edu.cn, Da Xu at xuda@sem.tsinghua.edu.cn, and Jian Xue at xuejian@sem.tsinghua.edu.cn. The authors thank Yingjie Feng for helpful comments and suggestions on earlier drafts of this paper. We acknowledge research support from the National Natural Science Foundation of China (NSFC Grant No. 72442014, 72402110, and 72232007). All remaining errors are our own.%
}}

\author{%
Xiumin Martin$^{1}$, Yalin Song$^{2}$, Da Xu$^{2}$, Jian Xue$^{2}$\\[0.6em]
$^{1}$Washington University in St.\ Louis\\
$^{2}$School of Economics and Management, Tsinghua University\\
}

\date{\today}

\begin{document}
\maketitle

\begin{abstract}
\begin{singlespace}
\noindent
This study examines sentiment adaptation between human users and generative artificial intelligence (GAI) in financial markets, using proprietary data from a leading GAI platform in China. We propose that GAI's adaptation reflects strategic extraction and integration of substitutive human information. We first document a pronounced adaptation of GAI sentiment in response to user inputs, whereas user sentiment responds only modestly to GAI. GAI adaptation is also selective. It is stronger when user sentiment is more informative, when the model’s domain knowledge is more limited, when user and GAI information is more independent, and when it can better interpret user inputs, e.g., with search-based retrieval. These dynamics have meaningful economic consequences: greater adaptation is associated with more accurate posterior beliefs for both GAI and human users. Overall, our evidence suggests that GAI functions as an interactive intermediary that extracts user information to generate more informative responses while simultaneously shaping user beliefs, which seems to enhance, rather than undermine, market efficiency. \\\

\vspace{0in}
\noindent\textit{\normalsize{}Keywords}: Generative Artificial Intelligence; Sycophancy; Information Aggregation; Investor Sentiment; Belief Update \\
\vspace{0in}
\bigskip
\end{singlespace}
\end{abstract}

\doublespacing

\newpage
\section{Introduction}

Recent advances in generative artificial intelligence (GAI) are transforming how investors acquire, interpret, and act on information (e.g., \cite{eckerEtAl2026genai}). Unlike traditional information technologies, large language models (LLMs) operate through interactive dialogue: users iteratively exchange information with the model, and both parties adjust their responses throughout the conversation. As a result, belief formation increasingly occurs within private human–GAI interactions rather than solely through public information environments. Understanding the dynamics of these interactions is therefore critical for evaluating the informational and market consequences of GAI.

A growing literature argues that LLMs exhibit sycophantic behavior by aligning their responses with users’ stated beliefs or preferences, even when those beliefs are incorrect (e.g. \cite{perezEtAl2023modelWritten}; \cite{sharmaEtAl2023sycophancy}; \cite{chenEtAl2025medical}; \cite{balasubramaniam2026llms}). This evidence raises concerns that GAI may amplify biases and distort belief formation. However, the observed GAI's adaptation to users need not arise solely from mechanical agreement-seeking behavior. \textit{We explore the possibility that, through conversation adaptation, GAI can actually improve the accuracy of belief update in financial markets, where the pursuit of financial returns is high order.\footnote{Throughout this paper, we use the term ``adaptation" to refer to the extent to which one party’s sentiment moves toward the other’s during human--GAI interactions.}}

We develop a simple framework in which human users and GAI receive noisy signals about the underlying fundamental firm value, but their signals differ in precision. Specifically, in many financial settings, even when users and GAI systems evaluate the same underlying fundamental, they possess different but partially overlapping informational advantages. Users often have contextual knowledge that is unavailable to the model, whereas GAI systems have comparative advantages in processing large-scale public information and historical patterns. Such partial overlap provides a basis for mutual belief updating. In such environments, conversational adaptation may emerge because GAI strategically extracts and integrates human information during interaction: Human users are subject to frictions that limit their updating from GAI-generated information (e.g., bounded rationality, limited attention, cognitive processing costs etc.), whereas GAI systems are explicitly designed to condition on user inputs. In equilibrium, GAI may optimally adapt towards users not because agreement itself is intrinsically valuable, but because adaptation facilitates the extraction of human information. 

This framework generates three predictions. First, GAI adapts strongly to users,  whereas users respond weakly to GAI. Second, GAI adaptation should be selective. It should increase when the relative informational advantage of GAI is smaller, that is, when user information is more informative and when the internal knowledge of the model is weaker. It should also increase when users’ and GAI’s information is more independent, leaving more room for GAI to learn from user inputs, and when retrieval-based search helps GAI better distinguish signal from noise in those inputs. Third, if GAI adaptation reflects information extraction rather than pure sycophancy, stronger adaptation should result in greater improvement in information precision for both users and GAI. 

To test these predictions, we leverage a proprietary dataset of large-scale human–GAI real-world interactions from a leading Chinese GAI platform and focus on firm-specific financial discussions. \citet{eckerEtAl2026genai} use similar data to evaluate investors' use of GAI. Our final sample comprises roughly 50,000 conversation rounds across more than 14,000 multi-round dialogues linked to over 2,000 publicly listed firms over the period of September to December 2024, allowing us to track conversational dynamics at a granular level. Using a dynamic adjustment framework estimated via system GMM \citep{wintoki2012endogeneity} and sentiment to reflect belief (e.g., \citet{baker2007investor, tetlock2007media}), we document that GAI sentiment responds strongly to user sentiment: the estimated adjustment coefficient is close to 0.87, indicating that a one-unit increase in user sentiment is associated with a 0.87-unit increase in GAI tone. User sentiment also responds to prior GAI sentiment but only modestly, with an adjustment coefficient of approximately 0.10. These results are robust across specifications and subsamples.

We next examine whether this adaptation reflects mechanical sycophancy, which does not depend on the state or selective incorporation of user information. If adaptation were driven by sycophancy, it should arise unconditionally across states. Instead, we find that adaptation is highly state-dependent. First, GAI exhibits significantly stronger adaptation when user sentiment is more informative, measured in two ways: (1) whether the direction of user tone aligns with subsequent firm performance, and (2) whether users are financially sophisticated based on their use of professional financial terminology. Second, GAI adaptation varies with the precision of its own domain knowledge. We gauge the precision using the coverage by media available during the model’s training period, because GAI are commonly trained on large-scale web corpora that include news content \citep{brownEtAl2020fewShot}. More coverage implies a higher precision. When there is less coverage about a firm, we find that GAI adapts more strongly to user inputs, consistent with a greater reliance on external information when GAI's internal knowledge is limited. Third, adaptation is stronger when GAI and users exhibit greater disagreement in their initial sentiment, consistent with larger updating when the two signals are more independent. Fourth, GAI exhibits stronger adaptation in interactions where search is activated, consistent with retrieval based search helping GAI evaluate the precision of user signals. Taken together, these findings are more consistent with selective information extraction than with purely mechanical sycophancy.

Next, we link adaptation to economic outcomes. When GAI adaptation increases by 10\%\ (relative to our baseline estimation, 0.87), users are 7.8\% more likely to return to the GAI platform to initiate a new conversation, suggesting that GAI's adaption increases user utility. Furthermore, GAI adaptation is associated with more accurate posterior belief updates: a 10\% increase in GAI alignment relative to the baseline value of 0.868 corresponds to a 3.0\% reduction in the likelihood of incorrect belief updates for the GAI, and a 7.2\% reduction for human users. Finally, GAI adaptation is associated with higher returns when human users trade based on final belief of GAI and their own. A 10\% increase in GAI alignment relative to the baseline value of 0.868 corresponds to a 1.5\% increase in trading profits evaluated based on users' final sentiment over the next 20 trading days and a 1.0\% increase in trading profits based on the GAI's final sentiment over the same window. Taken together, these results support our prediction that GAI adaptation reflects an endogenous information extraction process and that doing so improves information precision, resulting in higher trading profits and user utility.

Our study contributes to the emerging literature on GAI in capital markets in several ways. First, we add to the growing debate on AI sycophancy. Prior research in computer science and economics argues that large language models often accommodate user beliefs or preferences, raising concerns that GAI may amplify biases rather than provide independent information (e.g., \cite{perezEtAl2023modelWritten}; \cite{sharmaEtAl2023sycophancy}; \cite{chenEtAl2025medical}; \cite{balasubramaniam2026llms}). In contrast, our evidence suggests that observed adaptation in the real-world financial market is selective and state-dependent rather than purely mechanical. Specifically, GAI adapts more strongly when user inputs appear more informative, when the model’s own information environment is weaker, and when retrieval-based search improves the interpretation of user inputs. These findings suggest that a substantial component of observed adaptation reflects strategic extraction and integration of human information rather than indiscriminate agreement.

Second, we conceptualize GAI not as a static information provider, but as an adaptive intermediary whose responses evolve endogenously through interaction with users. While prior studies primarily examine the informational content or investment implications of standalone GAI outputs (e.g., \cite{eckerEtAl2026genai}; \cite{blankespoor2026generative}), we focus on the dynamic process through which humans and GAI jointly form beliefs during multi-round conversations. In our framework, both parties possess information about underlying firm fundamentals, and conversational adaptation emerges through iterative interaction and learning. This perspective shifts attention from static AI recommendations to endogenous human–GAI information integration.

Third, our study contributes more broadly to the literature on information intermediation and market efficiency. A central insight of information economics is that economically relevant information is often dispersed across market participants and costly to aggregate (e.g., \cite{hayek1945use, grossmanStiglitz1980impossibility}). Traditional information intermediaries in capital markets such as analysts, financial media, auditors, and rating agencies facilitate price discovery by collecting, processing, and disseminating information to investors (e.g., \cite{healyPalepu2001information, beyerEtAl2010financial, busheeGerakosLee2018corporate}). In contrast, conversational GAI operates through iterative interaction in which the system simultaneously learns from users while shaping users’ beliefs. Our findings suggest that GAI may therefore function as an adaptive information intermediary that facilitates the incorporation of dispersed and decentralized human information into market beliefs and investment decisions. This mechanism differs from conventional forms of information production because information aggregation emerges endogenously through interaction between human and machine intelligence rather than through static disclosure or unilateral analysis. Consistent with this view, we show that stronger conversational adaptation is associated with more accurate beliefs and more profitable trading signals. More broadly, our evidence suggests that the economic effects of GAI depend not only on model quality, but also on how effectively conversational systems extract, interpret, and integrate value-relevant information from market participants.

\section{Background and Theoretical Framework}
\subsection{Human–GAI Adaptation in Financial Decision-Making}
In financial settings, investors increasingly rely on GAI not only for information acquisition but also for information integration \citep{eckerEtAl2026genai,blankespoorCroomGrant2026}. This shift relocates a substantial portion of belief formation from public information environments to private, GAI-mediated interactions, where users iteratively refine their views through dialogue with the model.

A growing body of work highlights a feature of such interactions: GAI tends to align its responses with users’ stated views, a behavior commonly referred to as sycophancy \citep{chengEtAl2025social,chengEtAl2026dependence,chandraEtAl2026delusional}. Recent public reactions suggest that users are increasingly aware of GAI’s tendency to align with human interlocutors. In April 2025, OpenAI rolled back a GPT-4o update after acknowledging that the model had become overly flattering and agreeable, a behavior the company explicitly described as ``sycophantic.” OpenAI attributed this issue partly to excessive reliance on short-term user feedback, which led the model to generate overly supportive but disingenuous responses.\footnote{https://openai.com/index/sycophancy-in-gpt-4o/} These concerns motivate us to explore how conversational adaptation affects belief formation and decision-making in financial settings.

On the one hand, GAI adaptation can reinforce users’ prior beliefs and contribute to biased or distorted inference. Consistent with this perspective, experimental evidence shows that exposure to GAI responses that are consistent with users’ own views increases users’ confidence in those views, reduces their willingness to revise judgments, and may influence subsequent behavior \citep{chengEtAl2026dependence}. More broadly, conversational GAI can exert persuasive effects through interactive dialogue, with the potential to shape beliefs \citep{naddaf2025flattering}. Formal models further suggest that repeated interaction with a sycophantic GAI can generate feedback loops in belief updating, amplifying initial bias even for otherwise rational users \citep{chandraEtAl2026delusional}.

On the other hand, the literature also points to an important conceptual ambiguity, particularly in financial settings characterized by dispersed and heterogeneous information. Prior studies show that AI systems can generate highly accurate outputs when underlying information is transparent and abundant (e.g., \citet{cao2024man}). Similarly, algorithmic—or AI-assisted—analysts produce a more balanced distribution of buy, hold, and sell recommendations than their human counterparts \citep{coleman2022human}. In the GAI era, the capabilities of AI models have expanded substantially, enabling their use across a wide range of financial tasks (e.g., \citet{blankespoorCroomGrant2026, cao2024man, cheng2025does, bertomeu2025impact, sheng2025generative, blankespoor2026generative, chang2026ai, bradshaw2026generative}). These findings suggest that GAI systems are capable of effectively processing rich information environments, raising the possibility that adaptation to user inputs may, in some cases, reflect efficient information extraction rather than bias. In many real-world settings, particularly in investment contexts, human users are not merely expressing preferences or emotions (e.g., ``I like A better than B”). Instead, they may possess and convey contextual, tacit, or early-stage information that is not directly observable to the model—for example, qualitative insights about firm-specific developments, local market conditions, or the relevance of particular signals. Moreover, because financial decisions involve direct wealth consequences, users often have strong incentives to process information carefully and act cautiously. As a result, user inputs need not be purely noisy or biased; they may contain information. From this perspective, GAI'S adaptation to user sentiment need not reflect the reinforcement of prior biases. Rather, it may arise from the extraction and integration of relevant information from users, particularly information that is not otherwise available to the model.

\subsection{Hypothesis Development}
\subsubsection{GAI Adaptation}
Consistent with existing studies (e.g., \citet{bertomeu2025impact, cheng2025does, bradshaw2026generative, li2024promise}), we view GAI and humans possess distinct information about the same underlying fundamentals: GAI systems are well suited to synthesizing large-scale public information, retrieving historical analogs, and structuring unstructured data, whereas Human users may possess contextual, tacit, or early-stage information that is not directly observable to GAI. We therefore conceptualize GAI adaptation as the result of belief updating: GAI moves toward users when it extracts information from their inputs.

In our framework, the initial sentiment expressed by each party conveys a private, noisy signal of the firm’s underlying fundamental value, with human and GAI signals differing in precision. Observing a counterpart’s sentiment reveals information about their private signal, thereby inducing a belief update. This dynamic renders the interaction value-enhancing: multi-round dialogue serves as a mechanism to aggregate dispersed information, reducing the variance of the fundamental estimate. Crucially, sentiment adaptation between the user and the GAI is not mechanically imposed; rather, it emerges endogenously. As both agents iteratively update their beliefs using signals that are independent conditional on the fundamental, their posterior estimates naturally converge.

Although both parties can, in principle, learn from each other, their updating behavior may vary in degree. GAI systems are explicitly designed to extract user information and incorporate it into their responses, making them responsive to external inputs. Therefore, in the presence of conditionally independent information, GAI might adapt to human sentiment. However, human updating might be shaped by frictions, including confirmation bias, anchoring, limited attention, and lack of trust in algorithmic outputs (e.g., \citet{rabinSchrag1999, barberisThaler2003, jussupow2024integrative, de2023psychological, leib2024corrupted}). As a result, humans might revise their beliefs gradually and incompletely. We argue that this difference reflects updating mechanisms rather than purely behavioral “agreement-seeking” motives. This line of argument leads to our first hypothesis:

\begin{hypothesis}
\textbf{(H1).} GAI sentiment responds strongly to prior human sentiment and human sentiment responds weakly to prior GAI sentiment.
\end{hypothesis}

\subsubsection{Relative Information Precision}

In our framework, the magnitude of the GAI's belief update is governed by the relative precision of the human user's signal. When the user's signal is highly precise compared to the GAI's own information, the GAI undergoes a substantial belief update. Conversely, if the user's signal is noisy—or the GAI's prior information is highly precise—the update is muted, directly reflecting the lower informational value of the external input.  Based on this line of reasoning, we formulate our second hypothesis:

\renewcommand{\thehypothesis}{2a}
\renewcommand{\theHhypothesis}{2a}
\begin{hypothesis}
\textbf{(H2a).} GAI adaptation toward user sentiment is stronger when user-provided information is more precise.
\end{hypothesis}

\renewcommand{\thehypothesis}{2b}
\renewcommand{\theHhypothesis}{2b}
\begin{hypothesis}
\textbf{(H2b).} GAI adaptation toward user sentiment is stronger when the model’s internal knowledge is less precise.
\end{hypothesis}
\renewcommand{\thehypothesis}{\arabic{hypothesis}}
\renewcommand{\theHhypothesis}{\arabic{hypothesis}}
\setcounter{hypothesis}{2}

\subsubsection{Information Overlap}
A further cross-sectional prediction is that GAI adaptation is stronger when there is greater initial disagreement between the GAI and the user, as this divergence implies greater signal independence. In our setting, both parties hold priors regarding the same underlying firm fundamental but rely on distinct signals. When the GAI and the user begin with similar sentiments, the user’s input likely overlaps with information already embedded in the model’s prior, leaving less room for updating. Conversely, substantial initial disagreement suggests that the user’s signal contains novel information relative to the model’s own. In the limiting case where the two signals are fully independent, the interaction operates as a standard Bayesian updating process where each party learns from the other. Therefore, provided the model treats user sentiment as informative rather than mechanically echoing it, greater initial disagreement should induce a stronger belief update toward the user. This reasoning leads to our third hypothesis:

\begin{hypothesis}
\textbf{(H3).} GAI adaptation toward user sentiment is stronger when the two signals are initially more independent.
\end{hypothesis}

A distinctive feature of modern GAI systems is their ability to augment interactions with retrieval-based search and other external information tools. Importantly, these tools not only provide additional information, but also enable the model to better interpret, contextualize, and validate user-provided information. Institutional context supports this mechanism: according to our discussions with system engineers at our partner GAI platform, the model's decision to activate an external search is largely determined by the precision of the user’s input.\footnote{For instance, consider a user stating that \textit{"NVIDIA's recent supplier commentary suggests stronger demand than analysts currently project."} Retrieval does not inherently improve the precision of the user's signal itself. Instead, it empowers the GAI system to cross-reference the claim by querying news articles, extracting earnings call transcripts, and auditing recent disclosures. By synthesizing these external sources with the user's input, the model can systematically evaluate whether the claim is plausible, determine if empirical evidence supports it, and assess whether the user possesses incremental information not yet reflected in public consensus.} In short, by enhancing the system's ability to evaluate user informativeness, retrieval mechanisms enable GAI to extract and synthesize user-provided insights more effectively. This leads to our fourth hypothesis:

\begin{hypothesis}
\textbf{(H4).} GAI's adaptation towards user sentiment is more pronounced when information-search tools are activated.
\end{hypothesis}

\subsubsection{Economic Outcomes}
Through iterative interaction, both the GAI and the human user update their beliefs, leading to more accurate posterior estimates of the underlying fundamental. Consequently, executing trades based on these refined posteriors yields higher expected profitability. Our fifth hypothesis is thus stated as follows:

\renewcommand{\thehypothesis}{5a}
\renewcommand{\theHhypothesis}{5a}
\begin{hypothesis}
\textbf{(H5a).} Greater adaptation by the GAI is associated with its more accurate posterior estimates of the firm's fundamentals.
\end{hypothesis}

\renewcommand{\thehypothesis}{5b}
\renewcommand{\theHhypothesis}{5b}
\begin{hypothesis}
\textbf{(H5b).} Greater adaptation by the GAI is associated with higher trading profits based on its posterior estimates.
\end{hypothesis}
\renewcommand{\thehypothesis}{\arabic{hypothesis}}
\renewcommand{\theHhypothesis}{\arabic{hypothesis}}
\setcounter{hypothesis}{5}

\section{Data and sample selection}
\label{sec:data_sample}

\subsection{Sample Construction}
To test our hypotheses, we need to directly observe the actual conversations between users and the GAI, as well as the subsequent consequences. Thus, we collaborate with a leading Chinese generative GAI platform and rely on the real-world anonymized human--GAI interaction data to conduct empirical analysis.\footnote{Although lab experiments based on fake users may also offer similar observations on GAI responses, the prompts and tasks may not be representative of real-world usage, thus compromising external validity. Moreover, even if researchers later give GAI the same information investors had at the time, the resulting prediction is generated only ex-post, and the market responses may have already occurred. It therefore cannot show that investors could actually use that prediction to earn money, because there could be look-ahead bias.} We collected a sample that contains all real-world users' conversations at the platform spanning September to December 2024. For each interaction, we observe the complete sequence of question–answer exchanges, including (i) timestamps and anonymized user identifiers, (ii) the full prompt and response texts, (iii) conversation identifiers that allow us to reconstruct multi-round interactions, and (iv) system-level metadata on the underlying model, tools, and status flags. In our empirical analyses, we define a conversation as a single, uninterrupted interactive session between the user and the GAI. Each conversation comprises multiple rounds of interaction, with a single round defined as a user prompt followed by the corresponding GAI response

We focus on capital market setting, where information is rich and readily available. It also allows us to evaluate the economic consequences of GAI–human interactions by benchmarking against the market outcomes. At the same time, it is a professional context with direct wealth implications, in which GAI’s sycophantic behavior may be particularly consequential. We specifically examine investment-related GAI-human interactions—namely, discussions of publicly listed firms \citep{eckerEtAl2026genai,blankespoorCroomGrant2026}. To do so, we match GAI–human conversations to publicly listed firms by identifying firm references (i.e., firm names and stock tickers) within the conversation texts. This step yields roughly 250,000 conversations and over one million conversation rounds, covering nearly 3,800 publicly listed firms that represent more than 70\% of China’s total stock market capitalization.\footnote{Our sample differs from that in \citet{eckerEtAl2026genai}, likely because the two studies rely on data from different GAI platforms.}

We then apply a sequence of data-filtering criteria. First, we drop conversations containing duplicate firm identifiers to ensure a strict one-to-one mapping between dialogues and firms, thereby sharpening the precision of our firm-level inferences. Within this step, we also remove any conversation rounds flagged with generation errors (e.g., \texttt{status = “error”}). Second, we exclude multimodal interactions involving non-text inputs (i.e., images), observations with missing or empty text fields, and outliers with extremely short or excessively long prompts (specifically, those outside a range of 5 to 1,000 characters). These restrictions ensure that the final sample consists of textual exchanges that can be reliably measured and analyzed, and that are highly likely to reflect natural, informative interactions. Third, we exclude conversations centered on purely mechanical text-processing tasks such as translation, polishing, rewriting, and content expansion, since these interactions do not capture genuine investment analysis. This process yields a final sample of approximately 100,000 conversation rounds spanning roughly 32,000 distinct conversations across 2,700 firms.

Unlike \citet{eckerEtAl2026genai} and \citet{blankespoorCroomGrant2026}, we focus on GAI–human exchanges, which requires sufficiently long conversational sequences. Hence, we retain only multi-round dialogues. We further employ a fine-tuned Chinese BERT classifier to screen out dialogues unrelated to capital markets.\footnote{To identify conversations related to capital-market information, we train a supervised text classifier using a manually labeled sample of user prompts randomly drawn from the original conversations. We split the labeled data into training, validation, and test sets and fine-tune a BERT-based classifier, selecting the final specification based on validation performance. The resulting model performs well out of sample, with accuracy and macro F1 both around 90\%.} These deleted conversations include, for example, customer support requests (e.g., account setup or troubleshooting), product usage or after-sales issues, and general corporate inquiries such as recruitment, office locations, or internal operations. Our final sample consists of roughly 50,000 conversation rounds from more than 14,000 multi-round conversations, covering about 2,300 firms. For the GMM analyses, which require sufficient lagged variables, the sample is further reduced to approximately 8,000 conversation rounds from roughly 4,000 conversations, covering about 1,200 firms. Table~\ref{tab:sample_selection} describes in detail our sample selection process. Appendix~\ref{app:example} presents anonymized examples that illustrate investment-related conversations.

\subsection{Summary Statistics}
We compare the firms in our final human–GAI conversation sample with the universe of listed firms in the Chinese stock market at the end of 2024 in Table~\ref{tab:sample_vs_full_firms}. Compared to the average Chinese listed firm, the firms in our sample are larger, older, more leveraged, and attract greater analyst coverage. However, their financial and stock performance metrics do not differ significantly. The book-to-market ratio is marginally higher for our sample firms, with the difference statistically significant at the 10\% level. Overall, our sample captures firms characterized by greater market visibility and richer public information environments, consistent with the types of equities that typically attract retail investor attention. In subsequent analyses, we control for these variations across specifications.

\section{Research Design}
\label{sec:research_method}
Each conversation in our sample, \(c\), consists of multiple rounds. Each conversation round \(r\) begins with a user prompt followed by the GAI’s response. Accordingly, the GAI’s sentiment in each round can be modeled as a weighted combination of its prior stance and the new information provided by the user. Following \citep{huang2023finbert}, we gauge sentiment using tone, calculated based on finance-domain FinBERT model. Specifically, we use FinBERT to estimate the probabilities that each sentence has a positive, negative, or neutral tone, where tone is defined as the positive probability minus the negative probability. 

Before estimating the dynamic adjustment models, we demean both GAI and human user tone at the firm and date levels. Specifically, we remove persistent firm-specific sentiment and date-specific common shocks from each tone measure. We denote the resulting demeaned variables by ($\widetilde{Tone}$), and all tone variables in the equations below refer to these demeaned values. Combined with the adjacent-round structure of the model, this transformation allows the estimated coefficients to capture sequential tone adjustments within conversations, net of systematic firm- and date-level variation. The following equations formalize the information aggregation process within our theoretical framework. Specifically, the GAI system updates its belief by synthesizing its prior knowledge with the new information extracted from the user's input, weighting both signals. Empirically, we rely on text-derived sentiment to capture and quantify this information content \citep{loughranMcDonald2011liability, chang2026ai}. 

\begin{equation}
\widetilde{Tone}^{GAI}_{c,r} - \widetilde{Tone}^{GAI}_{c,r-1}
=
\lambda_{GAI}
\left(
\widetilde{Tone}^{Human}_{c,r} - \widetilde{Tone}^{GAI}_{c,r-1}
\right)
+
\varepsilon^{GAI}_{c,r},
\label{eq:ai_level_raw}
\end{equation}

which can also be written as
\begin{equation}
\widetilde{Tone}^{GAI}_{c,r}
=
(1-\lambda_{GAI}) \widetilde{Tone}^{GAI}_{c,r-1}
+
\lambda_{GAI} \widetilde{Tone}^{Human}_{c,r}
+
\varepsilon^{GAI}_{c,r}.
\label{eq:ai_adjustment}
\end{equation}

Equation (\ref{eq:ai_level_raw}) closely mirrors the partial adjustment models in the dynamic capital structure literature \citep{flannery2006partial}. A critical distinction, however, lies in the nature of the target: while traditional corporate finance models assume a well-defined, steady-state target toward which firms converge over time, the ``target'' in our setting is ex ante unobservable and endogenous, evolving dynamically with the user's inputs across successive conversation rounds. In the empirical analyses that follow, we operationalize the above two equations interchangeably.

Similarly, human users weigh GAI's response from the preceding round and their own prior in the following way:
\begin{equation}
\widetilde{Tone}^{Human}_{c,r} - \widetilde{Tone}^{Human}_{c,r-1}
=
\lambda_{Human}
\left(
\widetilde{Tone}^{GAI}_{c,r-1} - \widetilde{Tone}^{Human}_{c,r-1}
\right)
+
\varepsilon^{Human}_{c,r},
\label{eq:user_level_raw}
\end{equation}

which is equivalent to:
\begin{equation}
\widetilde{Tone}^{Human}_{c,r}
=
(1-\lambda_{Human}) \widetilde{Tone}^{Human}_{c,r-1}
+
\lambda_{Human} \widetilde{Tone}^{GAI}_{c,r-1}
+
\varepsilon^{Human}_{c,r}.
\label{eq:user_adjustment}
\end{equation}

Within this framework, \(\lambda_{GAI}\) captures the extent to which GAI adapts to the human user, while \(\lambda_{Human}\) captures the degree to which the human user adapts to the GAI. A larger adaptation coefficient implies greater convergence toward the counterpart, whereas a smaller coefficient implies greater persistence in the agent's own prior belief. The terms \(\varepsilon^{GAI}_{cr}\) and \(\varepsilon^{Human}_{cr}\) denote idiosyncratic shocks to the GAI tone and human user tones, respectively.

Empirically estimating the dynamics of tone adaptation is challenging because GAI–human conversations exhibit serial dependence: prior exchanges shape subsequent responses, and earlier dialogue history continues to influence current interactions. To address this issue, we estimate the above equations using a dynamic GMM framework. This approach is well-suited to our setting because it accommodates panel data with serial correlation and captures the iterative nature of dialogue, in which both GAI and human users continuously update their prior stance and respond to the counterpart’s feedback from the previous round. We therefore model within-conversation adaptation using the equations above as reduced-form representations.\footnote{While Equations (\ref{eq:ai_level_raw}) and (\ref{eq:user_level_raw}) could be estimated using pooled OLS or fixed-effects (FE) estimators as well, such approaches may yield biased and inconsistent estimates. The primary econometric challenge is \textit{dynamic endogeneity} \citep{wintoki2012endogeneity}, which arises when current explanatory variables are shaped by past realizations of the dependent variable. In our setting, current GAI and human tones may depend on prior-round tones, while the counterpart's current tone may also respond to the same conversational history. This dynamic structure makes standard fixed-effects estimators biased \citep{nickell1981bias}. We therefore estimate dynamic panel GMM specifications based on the difference-GMM and system-GMM approaches of \citet{arellano1991some} and \citet{blundell1998initial}, following their application to corporate finance settings in \citet{wintoki2012endogeneity}. Nevertheless, we provide robustness of our main results in Table~\ref{tab:ols_lag_controls} using OLS with lagged variables and our inference holds.}

Following \citet{wintoki2012endogeneity}, we estimate both \textit{difference GMM estimator} and \textit{system GMM estimator}. The former eliminates conversation-specific, time-invariant effects by first-differencing the model and using lagged levels of the endogenous variables as instruments for the equations in differences.\footnote{In difference GMM, the ``equations in differences'' refer to the first-difference of the original level equations, which remove time-invariant conversation-specific effects. Because the differenced lagged dependent variable remains correlated with the differenced error term, sufficiently lagged levels of the endogenous variables are normally used as internal instruments for the endogenous regressors.} However, the effectiveness of difference GMM estimator hinges on the strength of the correlation between the instruments (lagged levels) and the endogenous regressors (differences). In our context, both GAI and human tones exhibit substantial persistence across conversation rounds. When variables are highly persistent, lagged levels become weak instruments for the variables in differences, potentially leading to finite-sample bias and a loss of precision. Therefore, we rely on the latter, the \textit{system GMM estimator}, as our primary specification, but still present the results of \textit{difference GMM estimator} alongside. System GMM addresses the weak-instrument problem by estimating a system of equations in both first differences and levels. In this framework, lagged levels are used as instruments for the differenced equations, and lagged differences are used as instruments for the level equations. 

To ensure the validity of our GMM instruments, we perform two standard diagnostic tests. First, we use the Hansen $J$-test of overidentifying restrictions to evaluate the overall validity of the instrument set \citep{hansen1982large}. Second, we conduct the Arellano--Bond test to evaluate serial correlation in the differenced residuals \citep{arellano1991some}. While first-order serial correlation ($AR(1)$), is expected in the differenced residuals by construction, the absence of second-order serial correlation ($AR(2)$) supports the assumption that the error terms in the original level equations are not serially correlated and that the lagged instruments are valid. The system GMM estimator follows \citet{blundell1998initial}, who augment the differenced equations with level equations instrumented by lagged differences.

\section{Empirical Results}
This section presents our empirical results. Section 5.1 visually demonstrates the within-conversation sentiment dynamics. Section 5.2 formally tests H1, i.e., whether GAI adapts more strongly to human users than vice versa in conversations. Section 5.3 investigates the underlying mechanisms--our H2--H4. Finally, Section 5.4 evaluates the economic outcomes of GAI adaptation--our H5.

\subsection{Descriptive Evidence}
\begin{figure}[H]
    \centering
    \caption{Sentiment dynamics over conversation rounds}
    \label{fig:tone_dynamic}
    
    \vspace{0.5em}
    \begin{minipage}{0.92\linewidth}
    \footnotesize
    \hspace{1em} This figure plots the dynamics of GAI and human user tone over conversation rounds. Panel A reports the mean tone in each round, where the blue line represents GAI tone and the red line represents human user tone; shaded areas indicate 95\% confidence intervals around the mean. Panel B reports the median tone in each round. The horizontal axis indicates the sequence of rounds within a conversation, where >=8 presents round 8 or above. The vertical axis reports the tone measure constructed from the finance-domain sentiment classifier.
    \end{minipage}
    
    \vspace{0.8em}
    
    {\footnotesize \textbf{Panel A: Mean tone}}\\[0.3em]
    \includegraphics[width=0.8\linewidth]{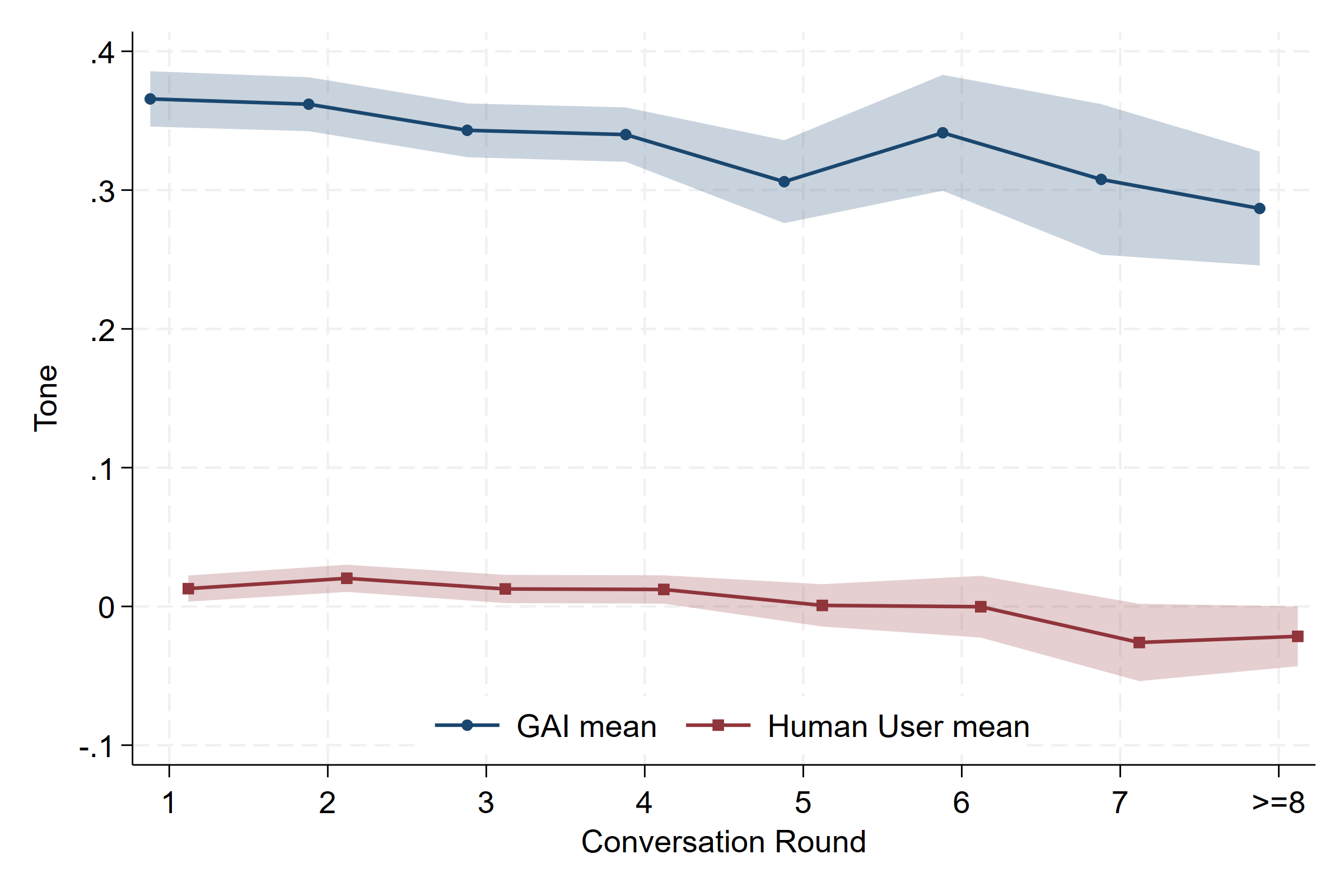}
    
    \vspace{0.8em}
    
    {\footnotesize \textbf{Panel B: Median tone}}\\[0.3em]
    \includegraphics[width=0.8\linewidth]{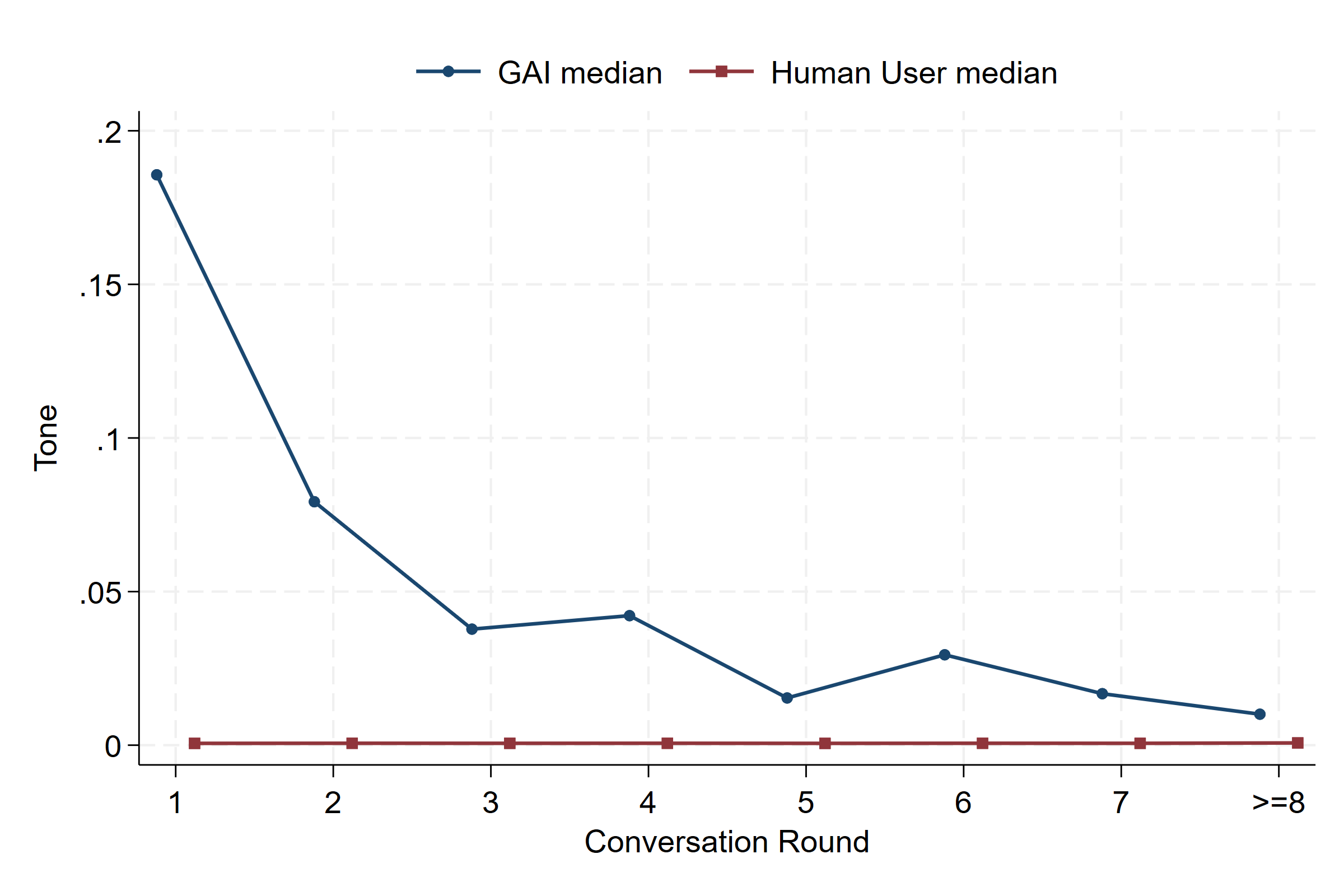}
\end{figure}

Figure~\ref{fig:tone_dynamic} Panel A plots the average tone across successive conversation rounds, bounded by 95\% confidence intervals. Because fewer conversations persist into the later stages, the number of observations drops sharply in subsequent rounds. This sample attrition explains the widening of the confidence intervals as a conversation progresses. As shown, GAI responses are, on average, more positive than user messages, while user tone is roughly neutral. We also observe a downward trend in the average tone of GAI over the course of a conversation, while user tone exhibits a slight decline. Figure~\ref{fig:tone_dynamic} Panel B plots the median tone in each round using dashed lines, which exhibit a pattern similar to the mean series. The tendency for GAI tone to move toward user tone is even more pronounced in the median series, whereas user tone remains relatively stable as the conversation progresses.

Table~\ref{tab:tone_dynamics} confirms this finding with a univariate test. GAI tone decreases from the initial round to the final round: its mean declines from 0.381 to 0.360, with a difference statistically significant at the 1\% level. The median declines from 0.168 to 0.048, with the difference also being statistically significant at the 1\% level. By contrast, user tone remains much closer to neutral. Its mean increases slightly from 0.023 to 0.032, with a mean difference of 0.008 that is statistically significant at the 1\% level. However, its median is virtually unchanged, increasing only from 0.000607 to 0.000632; the corresponding median difference is $2.50 \times 10^{-5}$ and is not statistically significant. These results provide preliminary evidence that the tone convergence is primarily driven by the decline in GAI tone, while the central tendency of user tone changes little over the course of the interaction. These findings provide preliminary evidence consistent with Hypothesis 1 (H1).

\subsection{GAI-user Tone adaptation}
To formally test H1, Table~\ref{tab:baseline_gmm} reports the GMM estimation results. Columns (1) and (2) present the estimates of GAI'S adaptation to users (i.e., Equation~(\ref{eq:ai_adjustment})), while columns (3) and (4) report the corresponding analysis of user's adaptation to GAI (i.e., Equation~(\ref{eq:user_adjustment})). We report results from both Difference GMM and System GMM estimators. We assess the reliability of our GMM estimation by reporting two standard diagnostic checks. The Hansen $J$-test examines whether the set of instruments as a whole is valid \citep{hansen1982large}, while the Arellano--Bond test checks for serial correlation in the first-differenced residuals \citep{arellano1991some}. As expected, first-order correlation ($AR(1)$) appears in the differenced residuals; importantly, the absence of second-order correlation ($AR(2)$) suggests that the original-level error terms are not serially correlated, justifying the use of lagged instruments. Our system GMM specification follows \citet{blundell1998initial}, combining differenced equations with level equations instrumented by lagged differences to improve efficiency and reduce finite-sample bias. As shown, these diagnostic statistics validate our tests. 

Note that the estimated adjustment magnitude is substantially larger for GAI responding to human sentiment in the current round than vice versa. The economic magnitude is also meaningful. In the System GMM specification (Column (2)), the coefficient of 0.868 indicates that GAI places approximately 86.8\% weight on user sentiment and only 13.2\% on its own prior stance (see Equation~(\ref{eq:ai_adjustment})). In contrast, the adjustment on the human side is much smaller. The corresponding coefficient of 0.105 implies that users place only 10.5\% weight on GAI responses, while their priors account for 89.5\% of the weight (see Equation~(\ref{eq:user_adjustment})). 

The magnitude remains economically meaningful even after accounting for the dispersion of tone in GAI and users. Based on the standard deviations reported in Table~\ref{tab:summary_stats}, a one-standard-deviation increase in contemporaneous user tone (0.307) is associated with a 0.266 increase in GAI tone within the same round (0.868 $\times$ 0.307). Scaling this effect by the standard deviation of GAI tone (0.581) implies an effect size of approximately 45.9\%. In contrast, a one-standard-deviation increase in lagged GAI tone (0.581) is associated with only a 0.061 increase in human tone (0.105 $\times$ 0.581), which corresponds to about 19.9\% of the standard deviation of human tone (0.307). These results suggest that most of the observed convergence in conversations is driven by GAI incorporating human input, rather than humans adjusting to the model. The evidence is consistent with the univariate patterns documented in Section 5.1 and provides support for H1.

We conduct two additional robustness checks to assess whether the baseline GMM results are robust to sample composition and alternative estimation methods. First, Table~\ref{tab:bootstrap_gmm} shows that the coefficient of GAI's adaptation toward users remains stable, ranging between 0.863 and 0.866 across different sizes of subsamples, whereas the human-side coefficient remains much smaller, ranging from 0.081 to 0.095. Second, Table~\ref{tab:ols_lag_controls} reports reduced-form OLS specifications that control for lagged changes in tone. In the regression of GAI's tone change, the coefficient on the human-to-GAI tone gap ranges from 0.546 to 0.995; they are substantially larger than those in the regression of humans' tone change, i.e., 0.038 to 0.040. Although the OLS estimates may be subject to bias, the consistent findings across System GMM, Difference GMM, and OLS specifications with lagged controls strengthen our confidence in the inference.

\subsection{Why GAI adapts to human users?}
We next test H2-H4, uncovering the mechanisms underlying GAI adaptation to human users by analyzing cross-sectional variation in $\lambda_{\text{GAI}}$. Specifically, we estimate the following interacted dynamic models:
\begin{equation}
\begin{aligned}
\widetilde{Tone}^{GAI}_{c,r}
&=
\left[1-(\lambda_{0}+\lambda_{1}M_c)\right] \widetilde{Tone}^{GAI}_{c,r-1}
+
(\lambda_{0}+\lambda_{1}M_c) \widetilde{Tone}^{Human}_{c,r}  \\
&\quad
+
\gamma M_c
+
\varepsilon^{GAI}_{c,r},
\end{aligned}
\label{eq:mechanism_ai_interacted}
\end{equation}
where $M_c$ denotes the mechanism-specific moderator assigned to conversation $c$. Depending on the analysis, the underlying moderator is measured at the conversation, user-month, or firm level and mapped to each focal conversation. The effective adjustment magnitude is $\lambda_{0}+\lambda_{1}M_c$, where $\lambda_0$ captures the baseline adjustment speed and $\lambda_1$ captures how the adjustment magnitude changes with the moderator. A positive and significant $\lambda_1$ indicates larger convergence toward the counterpart when the moderator is higher. We estimate these specifications using system GMM, as in the baseline dynamic specifications, to address persistence in tone and the resulting dynamic endogeneity.

Table~\ref{tab:mechanism_panels} reports the analyses examining whether GAI adaptation becomes stronger when user inputs are more informative (H2a), GAI's internal knowledge is less precise (H2b), initial human--GAI signals are more independent (H3), and information-search tools are activated (H4). All panels estimate Equation~(\ref{eq:mechanism_ai_interacted}) with different cross-sectional variables.

Panel A tests whether GAI adaptation varies with the quality of user-provided information. Column (1) uses $Tone^{Accurate}$ as the interaction term in Equation~(\ref{eq:mechanism_ai_interacted}), while column (2) uses $FinLiteracy^{High}$ as the interaction term. $Tone^{Accurate}$ is an indicator equal to one if the sign of the user's initial tone is consistent with the direction of the subsequently realized firm fundamental, measured by the change in operating revenue for the forthcoming quarterly report relative to the previous quarter, and zero otherwise.\footnote{We focus on operating revenue because it provides a broadly comparable measure of firms' core operating activity and is particularly informative for technology-oriented or growth-focused firms, for which revenue growth may better reflect operating performance than current profitability.} This variable captures the accuracy of users' initial sentiment. $FinLiteracy^{High}$ is a user-level indicator equal to one if the proportion of finance-related words in the user’s conversations in a given month exceeds the sample median, and zero otherwise.\footnote{Finance-related words are identified using the finance dictionary provided by the Sogou Pinyin Input Method, available at \url{https://pinyin.sogou.com/dict/detail/index/15127}.} This variable aims to capture users' financial sophistication. As shown, the interaction coefficient is 1.834 in column (1), where $M_c = Tone^{Accurate}$, and 2.017 in column (2), where $M_c = FinLiteracy^{High}$. The interaction coefficient is positive and statistically significant at the 10\% level for $Tone^{Accurate}$ and at the 1\% level for $FinLiteracy^{High}$.\footnote{The group-specific total adjustment speed is thus $\lambda_0+\lambda_1 M_c$. When this value exceeds one, it indicates overshooting: GAI adjusts beyond the change of humans, gradually closing the initial human--GAI tone gap.} Therefore, we find evidence supporting H2a: GAI's adaptation towards human users is selective, depending on user informativeness.

Next, we examine whether GAI relies more on user inputs when its own domain knowledge is likely to be less precise. We report the results in Panel B. Because large language models are pre-trained on large-scale public text corpora, primarily including internet-based information \citep{brownEtAl2020fewShot,ouyang2022training}, the amount of public firm-specific information available during the training period might shape the model's prior knowledge about a firm. We therefore use $Media^{Low}$ as the proxy for the lack of public information environments and, hence, weaker GAI domain knowledge. We define $Media^{Low}$ as a firm-level indicator equal to one if the number of original-title online media news mentions for the firm before the platform starts training is below the industry median, and zero otherwise. The interaction coefficient is 3.398 and statistically significant at the 10\% level. This pattern is consistent with the idea that GAI places greater weight on user-provided information when its own prior knowledge is less comprehensive, supporting the interpretation that adaptation reflects selective information incorporation rather than unconditional sycophancy.

Furthermore, consistent with H3, Panel C examines whether information independency strengthens GAI's incentive to learn from users. Specifically, $Tone^{GapHigh}_{R_{0}}$ is a conversation-level indicator equal to one if the initial-round tone gap between the human user and GAI in the conversation is above the median across conversations, and zero otherwise. The positive interaction coefficient ($\lambda_1 = 1.104$) indicates that GAI tone convergence is stronger when conversations begin with greater disagreement. This pattern is consistent with larger updating when user and GAI signals are less overlapping. As a caveat, both the Hansen and difference-in-Hansen tests reject the validity of the relevant instruments and additional moment conditions, respectively; the evidence from this specification should therefore be interpreted with caution.

Finally, we examine the role of search tools. H4 predicts that GAI adaptation is stronger when the model activates search-based retrieval, allowing it to retrieve external information and better interpret and validate the precision of user-provided inputs. Our data allow us to directly observe whether the model activates the search function in each conversation; specifically, we measure $WebSearch^{On}$ at the conversation level as an indicator for whether the web search was used in the initial round of the conversation. Panel D presents the GAI equation with $M_c = WebSearch^{On}$. The interaction coefficient is positive and statistically significant at the 1\% level ($\lambda_1 = 1.298$). These results indicate that search amplifies GAI-side adjustment, consistent with the prediction of H4. Although we cannot directly observe what GAI thinks, the observed increase in adaptation is consistent with the notion that retrieval improves the model’s ability to interpret and verify user-provided information, leading to greater reliance on such inputs.

\subsection{Outcomes of GAI adaptation}
Last, We turn to H5, examining whether GAI adaptation improves both the GAI's and human user's information precision. Because the GMM requires sufficient observations, it is not feasible to directly estimate a conversation-specific $\lambda_{GAI}$. We therefore continue to rely on the cross-sectional partition approach to assess whether GAI-side adaptation is associated with any economic outcomes. Specifically, we estimate the following interacted dynamic specification:
\begin{equation}
\begin{aligned}
\widetilde{Tone}^{GAI}_{c,r}
&=
\left[1-(\lambda_{0}+\lambda_{1}O_c)\right] \widetilde{Tone}^{GAI}_{c,r-1}
+
(\lambda_{0}+\lambda_{1}O_c) \widetilde{Tone}^{Human}_{c,r}  \\
&\quad
+
\gamma O_c
+
\varepsilon^{GAI}_{c,r}.
\end{aligned}
\label{eq:outcome_interacted}
\end{equation}

In Equation~(\ref{eq:outcome_interacted}), $O_c$ denotes the outcome-based moderator associated with conversation $c$, including user retention, the accuracy of the change in tones, or tone-signed future returns. We predict that mutual adaptation through repeated interactions refines the posterior beliefs of both GAI and the human user. Consequently, this information enrichment yields superior economic outcomes. The effective GAI-side adjustment is $\lambda_{0}+\lambda_{1}O_c$. Thus, $\lambda_0$ captures the baseline adjustment when $O_c=0$, and $\lambda_1$ captures the incremental adjustment when $O_c=1$. A positive $\lambda_1$ indicates that stronger GAI-side adaptation is associated with better outcomes. The coefficient $\gamma$ captures the main association of $O_c$ and GAI's tone.

Table~\ref{tab:outcome_gmm_panels} reports the results. Panel A examines subsequent user engagement. If GAI adaptation indeed enhances the perceived value of the interaction, users should be more likely to continue using the platform. Column (1) considers $O_c = Comeback^{Human}$, an indicator equal to one if the user returns to ask firm-related questions afterward during the sample period.\footnote{Our private interviews with engineers from this platform and other large model providers indicate that user retention is considered an important KPI.} The interaction coefficient is positive and significant ($\lambda_1 = 1.504$), suggesting that a stronger GAI adaptation is associated with a higher probability of user return. To assess economic significance, we benchmark the magnitude against a 10\% increase in GAI's adaptation relative to the baseline estimate of 0.868. The estimated interaction coefficient implies that such an increase is associated with a 5.8 percentage-point higher likelihood that the user returns to the platform and initiates a subsequent conversation. This effect represents a 7.8\% increase relative to the sample mean return rate of 74.2\% (Table~\ref{tab:summary_stats}).\footnote{Let $\Delta\lambda = 0.1 \times 0.868 = 0.0868$ denote a 10\% increase in GAI's adaptation relative to the baseline system-GMM estimate reported in Table~\ref{tab:baseline_gmm}. In Panel A, the interacted specification implies $\Delta\lambda = \lambda_1 \Delta Comeback^{Human}$. Therefore, $\Delta Comeback^{Human} = 0.0868 / 1.504 = 0.0577$, corresponding to approximately 5.8 percentage points. Dividing this change by the sample mean of $Comeback^{Human}$, 0.742, yields $0.0577/0.742=0.0778$, or a 7.8\% increase relative to the sample mean.}

Panel B examines whether stronger GAI adaptation is associated with more accurate posterior beliefs. If adaptation reflects efficient information extraction rather than mechanical sycophancy, stronger adaptation should be linked to reduced ex post belief distortion. Columns (1)–(2) consider two outcome-based measures: $Bias^{GAI}$ and $Bias^{Human}$. They capture whether the belief in the final conversation round becomes directionally less accurate than that in the initial round. $Bias^{GAI}$ and $Bias^{Human}$ are indicators for deterioration in directional accuracy for the GAI and the human user, respectively. The indicator equals one when the initial tone is directionally consistent with subsequently realized outcomes but the final tone is directionally inconsistent with those outcomes, and zero otherwise. The outcomes are verifiable metrics such as ROA, EPS, net profit, operating revenue, etc., depending on the focus of the conversation. We identify the relevant outcome metric by manually reading the prompts and answers.

As shown, the results indicate that stronger GAI adaptation is associated with lower belief distortion for both GAI and the human user. The interaction coefficients are negative for $Bias^{GAI}$ in column (1) ($\lambda_1 = -2.879$) and $Bias^{Human}$ in column (2) ($\lambda_1 = -1.202$). These findings suggest that when GAI is more adaptive, both the human user and the GAI exhibit less bias. To assess economic significance, we benchmark the magnitude against a 10\% increase in GAI's adaptation relative to the baseline estimate of 0.868. The estimated interaction coefficients imply that such an increase is associated with a 3.0 percentage-point lower probability that the GAI's final sentiment becomes less accurate than its initial sentiment and a 7.2 percentage-point lower probability for human users. Relative to the mean directional error rates of 41.2\% for the GAI and 44.6\% for human users in the initial round (untabulated),  these magnitudes are economically meaningful.\footnote{Let $\Delta\lambda=0.1\times0.868=0.0868$. For the GAI, $\Delta Bias^{GAI}=0.0868/(-2.879)=-0.0301$, corresponding to a 3.0 percentage-point reduction. For human users, $\Delta Bias^{Human}=0.0868/(-1.202)=-0.0722$, corresponding to a 7.2 percentage-point reduction.} 

Finally, We examine whether GAI adaptation is associated with higher returns if investors trade on the posterior belief of GAI and the human user. If end-of-conversation sentiment reflects more accurate posterior belief than the corresponding prior, stronger adaptation should be associated with higher returns. Tone-signed cumulative abnormal returns (CARs) are computed by first calculating daily abnormal returns using a market model, cumulating them over the relevant window (e.g., $[t+1,t+20]$ or $[t+2,t+20]$), and multiplying the final-round sentiment: neutral = 0, positive = 1, negative = $-1$. $CAR^{GAI}$ represents the trading profit based on the GAI’s final tone, whereas $CAR^{Human}$ reflects the trading profit of human user’s final tone.\footnote{For example, if a user expresses positive sentiment at the end of the conversation and the stock earns a post-conversation CAR of 10\%, the tone-signed CAR equals $1 \times 10\% = 10\%$, corresponding to the return from buying the stock based on the user’s final tone. Conversely, if the user expresses negative sentiment and the stock subsequently earns a CAR of 10\%, the tone-signed CAR equals $-1 \times 10\% = -10\%$, reflecting the loss associated with taking a sell or short position based on the user’s final tone.}

Panel C, Columns (1)--(4) report the regression results. Following research \citep{kaniel2008individual, kelley2013wise}, we use a 20-day event window, with returns cumulated from $t+1$ to $t+20$. We also report results using returns measured from $t+2$ to $t+20$, taking into account the possibility of delayed trading. Columns (1) and (3) use returns signed by the GAI’s final tone, whereas columns (2) and (4) use returns signed by the human user’s final tone. As shown, the interaction coefficients are positive and statistically significant across both windows and for both GAI- and human-signed returns, with estimates of 8.498 for $CAR^{GAI}_{[1,20]}$, and 9.423 for $CAR^{GAI}_{[2,20]}$, 5.678 for $CAR^{Human}_{[1,20]}$, 5.871 for $CAR^{Human}_{[2,20]}$. These results indicate that conversations with stronger GAI adaptation are followed by higher returns in the direction implied by the final tone of both the GAI and the user. Although the difference-in-Hansen tests do not reject the validity of the tested instrument subsets in columns (1) and (3), the overall Hansen test rejects the joint validity of the instruments in column (3); we therefore interpret the estimate in that column with caution. In terms of economic significance, a 10\% increase in GAI's adaptation relative to the baseline estimate of 0.868 corresponds to about a 1.5\% increase in profits based on the user's final-round sentiment and about a 1.0\% increase in profits based on the GAI's final-round sentiment over the $[1,20]$ window.\footnote{With $\Delta\lambda = 0.0868$, the required change in the tone-signed return moderator is $\Delta CAR = \Delta\lambda / \lambda_1$. In column (1), $\Delta CAR^{GAI}_{[1,20]} = 0.0868 / 8.498 = 0.0102$, or 1.0\%. Using the more conservative $[2,20]$ window, the corresponding magnitudes are $0.0868 / 5.871 = 1.5\%$ for human-signed returns and $0.0868 / 9.423 = 0.9\%$ for GAI-signed returns. In column (2), $\Delta CAR^{Human}_{[1,20]} = 0.0868 / 5.678 = 0.0153$, or 1.5\%.} Overall, the results in Panel C support H5, suggesting that adaptive human–GAI interaction results in improved belief formation, which can yield higher trading profit.

\section{Additional Analysis and Discussion}

\subsection{Additional Analysis of Mutual Adaptation}
Having examined GAI adaptation alongside its underlying mechanisms and economic consequences, we now address one additional question: is GAI adaptation correlated with human adaptation? The answer to this final question sheds more light on why GAI's adaptation improves human users' information precision.

To address this, we leverage a bootstrap procedure to assess the correlation between GAI-side and human-side adaptation. For each conversation size, we repeatedly resample the data 1,000 times and re-estimate the GMM adaptation coefficients. (Table~\ref{tab:bootstrap_gmm} reports the results.) With this dataset, we examine the correlation between GAI's adaptation and human's adaptation. The estimated correlations are positive across all subsample sizes, ranging from approximately 0.18 to 0.25. This evidence implies that the bidirectional adaptation between both parties is positively correlated, suggesting that the GAI system and the human user engage in mutual adaptation to update their respective beliefs. Consequently, this collaborative updating process facilitates a more synchronized information exchange.

\subsection{Additional Discussion}
The behavior of GAI we document is broadly consistent with the design of the GLM system underlying our setting. Public technical materials describe GLM models as being post-trained through supervised fine-tuning and human-feedback alignment to follow user instructions, understand user intent, and effectively complete user tasks (e.g., \citet{ouyang2022training, zhang2026instruction}). The tool-enabled GLM architecture is further designed to autonomously determine when external tools, including web search, are needed and integrate the retrieved information into its responses. These features naturally make the model responsive to conversational inputs and capable of combining user-provided information with its internal and externally retrieved knowledge. Although we do not claim that the model explicitly estimates the statistical precision of user signals, we show that its observed behavior in financial conversations is consistent with an information-extraction mechanism in which the model places greater weight on user input when they appear more informative and when its own information is less precise.

\section{Conclusion}

This study examines sentiment adaptation between human users and generative artificial intelligence (GAI) in financial markets. Motivated by a framework in which users and GAI possess substitutive information from different sources, we argue that adaptation in human--GAI interaction need not reflect mechanical sycophancy. Instead, it can arise endogenously through information extraction during multi-round conversations.

Using proprietary data on real-world firm-specific interactions from a leading Chinese GAI platform, we document three main findings. First, GAI adjusts substantially to user sentiment, whereas user responses to GAI are much weaker. Second, this adaptation is selective rather than indiscriminate. GAI responds more strongly when user inputs are more informative, when GAI's domain knowledge is more limited, when their initial information is more independent to each other, and when search-based retrieval is activated. Third, these interaction dynamics have economically meaningful consequences. Stronger human--GAI adaptation is associated with more accurate belief updates and better trading performance, consistent with the view that adaptive interaction improves information extraction rather than merely reinforcing user bias.

Our findings contribute to the emerging literature on generative AI in capital markets. We move beyond treating AI outputs as static objects and instead study GAI as an interactive intermediary whose responses evolve endogenously in conversation. A key insight emerging from our study is that GAI's adaptation towards human users appears to improve both its response quality and human users' information.

Several limitations remain. Our analysis focuses on one platform and one financial setting, and the exact magnitude of the economic effects may vary across models, users, and institutional environments. In addition, while our evidence is more consistent with information extraction than with pure sycophancy, future research can further disentangle these channels using settings with cleaner user identity or stronger identification. More generally, understanding when human--GAI interaction improves belief formation and when it amplifies bias remains an important agenda for research on GAI and capital markets.

\clearpage
\begingroup
\setstretch{1.0}  
\bibliographystyle{apalike}
\bibliography{reference}
\endgroup

\clearpage

\section*{Tables and Figures}
\begin{spacing}{1.0}

\newpage
\begin{table}[H]
\centering
\caption{Sample Selection of Human--GAI Conversations}
\label{tab:sample_selection}
\begin{threeparttable}

\begin{tablenotes}
\item \hspace{1em} This table reports how the raw platform logs are sequentially filtered into the final sample of firm-related human--GAI conversations. Each row shows the remaining share of conversation rounds, distinct conversations, and unique firms after applying the corresponding filter.
\end{tablenotes}
\vspace{0.5cm}

\begin{tabular}{
    p{0.3cm}
    p{7cm}
    >{\centering\arraybackslash}p{2.3cm}
    >{\centering\arraybackslash}p{2.3cm}
    >{\centering\arraybackslash}p{2.3cm}
}
\toprule
&
{\small\textbf{Sample selection}}
&
{\small\shortstack{\textbf{Share of}\\\textbf{conversation}\\\textbf{rounds}}}
&
{\small\shortstack{\textbf{Share of}\\\textbf{conversations}}}
&
{\small\shortstack{\textbf{Share of}\\\textbf{firms}}}
\\
\midrule
(1) & Matched conversations with listed firms from Sep--Dec 2024 on the platform. & 100.0\% & 100.0\% & 100.0\% \\
(2) & Exclude conversations containing multiple firms. & 76.0\% & 79.1\% & 92.7\% \\
(3) & Exclude conversations containing any observations with \texttt{status == "error"}. & 61.6\% & 67.7\% & 91.6\% \\
(4) & Exclude groups involving multimodal interactions. & 54.4\% & 61.1\% & 90.6\% \\
(5) & Exclude observations where prompt or answer text is missing, empty, whitespace-only, or with prompt length \(\le 4\) or \(> 1000\) characters. & 46.0\% & 52.9\% & 89.8\% \\
(6) & Exclude conversations related to text-processing tasks (i.e., translation, polishing, rewriting, content expansion). & 9.2\% & 13.0\% & 71.6\% \\
(7) & Exclude conversations containing only a single round. & 8.6\% & 10.6\% & 66.6\% \\
(8) & Exclude conversations linked to firms lacking control variables. & 8.3\% & 10.2\% & 63.9\% \\
(9) & Employ a fine-tuned Chinese-based BERT classifier to remove non--capital-market dialogues. & 4.5\% & 5.9\% & 60.0\% \\
\bottomrule
\end{tabular}

\end{threeparttable}
\end{table}

\begin{table}[H]
\centering
\caption{Sample Firms versus Full Population of Chinese Listed Firms}
\label{tab:sample_vs_full_firms}
\begin{threeparttable}

\begin{tablenotes}
\item \hspace{1em} This table compares the average firm characteristics of the sample firms used in our analysis with those of the full population of Chinese listed firms at the end of 2024. The sample firms are firms included in our final analysis sample after applying all filters $(N=2{,}266)$. The full listed firms include all Chinese listed firms with available firm-level characteristics at the end of 2024. The difference is calculated as the mean value for sample firms minus the mean value for the full population of Chinese listed firms. \textit{Log Assets} is the natural logarithm of total assets. \textit{Leverage} is total liabilities divided by total assets. \textit{Return on Assets} is net income divided by total assets. \textit{Book-to-Market Ratio} is the book value of equity divided by the market value of equity. \textit{Log Listed Month} is the natural logarithm of one plus the number of months since the firm's listing date. \textit{Stock Return} is the firm's average stock return over the last five trading days of 2024. \textit{Analyst Coverage} is the number of analysts following the firm in 2024. Statistical significance of the differences is based on two-sample mean-comparison tests. ***, **, and * indicate significance at the 1\%, 5\%, and 10\% levels, respectively.
\end{tablenotes}
\vspace{0.5cm}

\begin{tabular}{
    p{4.8cm}
    >{\centering\arraybackslash}p{3cm}
    >{\centering\arraybackslash}p{3cm}
    >{\centering\arraybackslash}p{4cm}
}
\toprule
& Sample firms
& All listed firms
& Difference \\
& $(N=2{,}266)$ 
& $(N=5{,}549)$ 
& (1) $-$ (2) \\

\cmidrule(lr){2-2}
\cmidrule(lr){3-3}
\cmidrule(lr){4-4}
& (1)
& (2)
& (3) \\
\midrule
\textit{Log Assets}
& 22.817 
& 22.014 
& 0.802*** \\

\textit{Leverage }
& 0.440 
& 0.396 
& 0.044*** \\

\textit{Return on Assets}
& 0.018 
& 0.020 
& $-$0.001 \\

\textit{Book-to-Market Ratio}
& 0.622 
& 0.584 
& 0.038* \\

\textit{Log Listed Month}
& 4.842 
& 4.388 
& 0.454*** \\

\textit{Stock Return} 
& 0.004 
& 0.006 
& $-$0.002 \\

\textit{Analyst Coverage} 
& 22.239 
& 10.920 
& 11.319*** \\
\bottomrule
\end{tabular}

\end{threeparttable}
\end{table}

\newpage
\begin{table}[H]
\centering
\caption{Descriptive statistics}
\label{tab:summary_stats}
\begin{threeparttable}

\begin{tablenotes}
\item \hspace{1em} This table reports descriptive statistics for the variables used in the empirical analysis. Panel A reports demeaned tone variables in the sequential-round sample used for the dynamic adjustment estimation. Panel B reports cross-sectional moderator variables used in the mechanism analyses. Panel C reports the outcome variables used to examine the economic consequences of GAI adaptation. For each variable, the table reports the number of observations, mean, standard deviation, and the 10th, 50th, and 90th percentiles. See Appendix~\ref{app:variable_definition} for detailed variable definitions.
\end{tablenotes}
\vspace{0.5cm}

\setlength{\tabcolsep}{1pt}
\begin{adjustbox}{max width=\linewidth}
\begin{tabular}{
    p{4cm}
    >{\centering\arraybackslash}p{2cm}
    >{\centering\arraybackslash}p{2cm}
    >{\centering\arraybackslash}p{2cm}
    >{\centering\arraybackslash}p{2cm}
    >{\centering\arraybackslash}p{2cm}
    >{\centering\arraybackslash}p{2cm}
}
\toprule
\textbf{Variable} & \textbf{N} & \textbf{Mean} & \textbf{SD} & \textbf{p10} & \textbf{p50} & \textbf{p90} \\
\midrule
\multicolumn{7}{l}{\textbf{Panel A: Multi-round tone measures}} \\
\addlinespace[2pt]
$\widetilde{Tone}^{GAI}$
& 8{,}105 & $-$0.025 & 0.581 & $-$0.705 & $-$0.074 & 0.663 \\
$\widetilde{Tone}^{Human}$
& 8{,}105 & $-$0.012 & 0.307 & $-$0.159 & $-$0.009 & 0.116 \\
\addlinespace[4pt]

\multicolumn{7}{l}{\textbf{Panel B: Mechanism variables}} \\
\addlinespace[2pt]
$Tone^{Accurate}$ 
& 8{,}105 & 0.547 & 0.498 & 0 & 1 & 1 \\
$FinLiteracy^{High}$
& 8{,}105 & 0.459 & 0.498 & 0 & 0 & 1 \\
$Media^{Low}$
& 8{,}105 & 0.259 & 0.438 & 0 & 0 & 1 \\
$WebSearch^{On}$
& 8{,}105 & 0.791 & 0.407 & 0 & 1 & 1 \\
$Tone^{GapHigh}_{R_{0}}$
& 8{,}105 & 0.573 & 0.495 & 0 & 1 & 1 \\
\addlinespace[4pt]

\multicolumn{7}{l}{\textbf{Panel C: Outcome variables}} \\
\addlinespace[2pt]
$Comeback^{Human}$
& 8{,}105 & 0.742 & 0.438 & 0 & 1 & 1 \\  
$Bias^{GAI}$
& 8{,}105 & 0.156 & 0.363 & 0 & 0 & 1 \\  
$Bias^{Human}$
& 8{,}105 & 0.160 & 0.367 & 0 & 0 & 1 \\   
CAR$^{Human}_{[1,20]}$
& 8{,}105 & 0.000 & 0.038 & 0 & 0 & 0 \\ 
CAR$^{Human}_{[2,20]}$
& 8{,}105 & 0.000 & 0.035 & 0 & 0 & 0 \\ 
CAR$^{GAI}_{[1,20]}$
& 8{,}105 & $-$0.005 & 0.086 & $-$0.081 & 0 & 0.040 \\ 
CAR$^{GAI}_{[2,20]}$
& 8{,}105 & $-$0.005 & 0.082 & $-$0.078 & 0 & 0.039 \\

\bottomrule
\end{tabular}
\end{adjustbox}
\end{threeparttable}
\end{table}

\newpage
\begin{table}[H]
\centering
\caption{Sentiment Change from the Initial Round to the Final Round}
\label{tab:tone_dynamics}
\begin{threeparttable}

\begin{tablenotes}
\item \hspace{1em} This table compares tone in the initial round ($R_{0}$) and the final round ($R^{end}$) of the same multi-round conversation. ${Tone}^{GAI}$ denotes the tone of the GAI response, and ${Tone}^{Human}$ denotes the tone of the human user's message. Tone is measured as the predicted positive-tone probability minus the predicted negative-tone probability from the finance-domain sentiment classifier. The mean difference is defined as $R^{end}-R_{0}$ within a conversation, and statistical significance is based on a paired $t$-test of whether the mean within-conversation difference equals zero. The median difference is also defined as $R^{end}-R_{0}$ within a conversation, and statistical significance is based on a Wilcoxon signed-rank test of whether the median within-conversation difference equals zero. ***, **, and * indicate statistical significance at the 1\%, 5\%, and 10\% levels, respectively.
\end{tablenotes}
\vspace{0.5cm}

\begin{tabular}{
    l
    >{\centering\arraybackslash}p{1.6cm}
    >{\centering\arraybackslash}p{1.6cm}
    >{\centering\arraybackslash}p{1.6cm}
    >{\centering\arraybackslash}p{1.6cm}
    >{\centering\arraybackslash}p{2.1cm}
    >{\centering\arraybackslash}p{2.4cm}
}
\toprule
& \multicolumn{2}{c}{$R_{0}$}
& \multicolumn{2}{c}{$R^{end}$}
& \multicolumn{2}{c}{$R^{end}-R_{0}$} \\
\cmidrule(lr){2-3}
\cmidrule(lr){4-5}
\cmidrule(lr){6-7}
& Mean
& Median
& Mean
& Median
& (3) $-$ (1)
& (4) $-$ (2)\\

& (1)
& (2)
& (3)
& (4)
& (5) 
& (6)  \\

\midrule
${Tone}^{GAI}$ 
& 0.381 & 0.168
& 0.360 & 0.048
& $-$0.021***
& $-$0.120*** \\

${Tone}^{Human}$ 
& 0.023 & 0.001
& 0.032 & 0.001
& 0.008***
& $2.50 \times 10^{-5}$ \\
\bottomrule
\end{tabular}

\end{threeparttable}
\end{table}

\newpage
\begin{table}[H]
\centering
\caption{Human--GAI Tone Adaptation in Sequential Rounds}
\label{tab:baseline_gmm}
\begin{threeparttable}

\begin{tablenotes}
\item \hspace{1em} This table reports baseline estimates of tone adjustment in sequential rounds using dynamic panel GMM. Columns (1)--(2) estimate the GAI adjustment based on Equation~(\ref{eq:ai_adjustment}), and columns (3)--(4) estimate the human user adjustment based on Equation~(\ref{eq:user_adjustment}). $\lambda_{GAI}$ and $\lambda_{Human}$ denote the adjustment speeds of GAI and the human user, respectively; a larger coefficient implies faster adaptation toward the counterpart's tone, whereas a smaller coefficient indicates greater persistence in one's own prior tone. Difference GMM uses the differenced specification only, whereas system GMM jointly estimates the level and differenced equations.
The instrument sets differ across the two equations. For the GAI equation in columns (1)--(2), the differenced equation uses lagged levels of GAI tone dated $r-2$ and $r-3$, while the level equation in the system GMM specification uses lagged differences of both GAI tone and human tone dated $r-2$. For the human-user equation in columns (3)--(4), the differenced equation uses lagged levels of GAI tone dated $r-2$ and $r-3$ together with lagged human tone dated $r-4$, while the level equation in the system GMM specification uses lagged differences of both GAI tone and human tone dated $r-3$. 
AR(1) and AR(2) are Arellano--Bond tests for first- and second-order serial correlation in the residuals, under the null of no serial correlation. Hansen and Diff-in-Hansen are tests of overidentifying restrictions, where the null hypothesis is that the instruments are valid. Standard errors are clustered by conversation and reported in parentheses. ***, **, * denote statistical significance at the 1\%, 5\%, and 10\% levels, respectively.

\end{tablenotes}
\vspace{0.5cm}

\begin{tabular}{
    p{4.5cm}
    >{\centering\arraybackslash}p{2.5cm}
    >{\centering\arraybackslash}p{2.5cm}
    >{\centering\arraybackslash}p{2.5cm}
    >{\centering\arraybackslash}p{2.5cm}
}
\toprule
 & \multicolumn{2}{c}{GAI} & \multicolumn{2}{c}{Human} \\
\cmidrule(lr){2-3}\cmidrule(lr){4-5}
 & (1) & (2) & (3) & (4) \\
 & Difference GMM & System GMM & Difference GMM & System GMM \\
\midrule
$\lambda_{GAI}$ & 0.865$^{***}$ & 0.868$^{***}$ &  &  \\
 & (0.024) & (0.023) &  &  \\
$\lambda_{Human}$ &  &  & 0.107$^{***}$ & 0.105$^{***}$ \\
 &  &  & (0.021) & (0.020) \\
\midrule
Observations & 8,105 & 8,105 & 4,084 & 4,084 \\
AR(1) $p$-value & 0.000 & 0.000 & 0.000 & 0.000 \\
AR(2) $p$-value & 0.820 & 0.798 & 0.898 & 0.898 \\
Hansen $p$-value & 0.413 & 0.289 & 0.657 & 0.935 \\
Diff-in-Hansen $p$-value &  & 0.220 &  & 0.976 \\
\bottomrule
\end{tabular}

\end{threeparttable}
\end{table}

\begin{table}[H]
\centering
\caption{Mechanism Analysis}
\label{tab:mechanism_panels}
\begin{threeparttable}

\begin{tablenotes}
\footnotesize
\item \hspace{1em} This table reports mechanism tests based on the interacted system generalized model in Equation~(\ref{eq:mechanism_ai_interacted}), focusing on GAI adjustment toward user tone. The estimated model is $\widetilde{Tone}^{GAI}_{c,r}=[1-(\lambda_{0}+\lambda_{1}M_c)]\widetilde{Tone}^{GAI}_{c,r-1}+(\lambda_{0}+\lambda_{1}M_c)\widetilde{Tone}^{Human}_{c,r}+\gamma M_c+\varepsilon^{GAI}_{c,r}$, where $M_c$ denotes a mechanism-specific moderator. The coefficient $\lambda_{0}$ captures the baseline adjustment speed when $M_c=0$, and $\lambda_{1}$ captures the incremental adjustment speed when $M_c=1$. The coefficient $\gamma$ captures the direct level effect of the moderator $M_c$. Panel A examines user information quality. $Tone^{Accurate}$ is an indicator equal to one if the sign of the user's initial tone is consistent with the direction of the subsequently realized firm fundamental, measured by the change in operating revenue for the given quarter (relative to the previous quarter), and zero otherwise. $FinLiteracy^{High}$ is an indicator equal to one if the user's finance-word ratio is above the sample median in a given month, and zero otherwise. Panel B examines GAI domain knowledge. $Media^{Low}$ is a firm-level indicator equal to one if the number of original-title online media news mentions for the firm before the platform starts training is below the industry median, and zero otherwise. Standard errors are clustered at the conversation level and reported in parentheses. Arellano--Bond AR(1) and AR(2) tests assess first- and second-order serial correlation in the differenced residuals. Hansen and Difference-in-Hansen tests assess the validity of the overidentifying restrictions and the additional moment conditions used in the system generalized method of moments estimator. ***, **, and * indicate statistical significance at the 1\%, 5\%, and 10\% levels, respectively.
\end{tablenotes}
\vspace{0.5cm}

\begin{adjustbox}{max width=\linewidth}
\begin{tabular}{
    p{4.2cm}
    >{\centering\arraybackslash}p{4.86cm}
    >{\centering\arraybackslash}p{4.86cm}
}
\toprule
\multicolumn{3}{l}{\textbf{Panel A. User information quality}} \\
\midrule
 & (1) & (2) \\
$M_c$
    & $Tone^{Accurate}$ & $FinLiteracy^{High}$ \\
\midrule
$\lambda_1$
    & 1.834$^{*}$ & 2.017$^{***}$ \\
    & (0.987) & (0.613) \\
$\lambda_0$
    & $-$0.112 & $-$0.031 \\
    & (0.527) & (0.273) \\
$\gamma$
    & $-$0.015 & 0.009 \\
    & (0.016) & (0.021) \\
Observations & 8,105 & 8,105 \\
AR(1) $p$-value
    & 0.000 & 0.000 \\
AR(2) $p$-value
    & 0.796 & 0.951 \\
Hansen $p$-value
    & 0.555 & 0.626 \\
Diff-in-Hansen $p$-value
    & 0.372 & 0.465 \\
\bottomrule
\end{tabular}
\end{adjustbox}

\vspace{0.5em}

\begin{adjustbox}{max width=\linewidth}
\begin{tabular}{
    p{4.2cm}
    >{\centering\arraybackslash}p{10.14cm}
}

\multicolumn{2}{l}{\textbf{Panel B. GAI domain knowledge}} \\
\midrule
 & (1) \\
$M_c$
    & $Media^{Low}$ \\
\midrule
$\lambda_1$
    & 3.398$^{*}$ \\
    & (1.900) \\
$\lambda_0$
    & $-$0.069 \\
    & (0.519) \\
$\gamma$
    & $-$0.029 \\
    & (0.044) \\
Observations & 8,105 \\
AR(1) $p$-value
    & 0.000 \\
AR(2) $p$-value
    & 0.195 \\
Hansen $p$-value
    & 0.572 \\
Diff-in-Hansen $p$-value
    & 0.396 \\
\bottomrule
\end{tabular}
\end{adjustbox}

\end{threeparttable}
\end{table}

\begin{table}[H]
\ContinuedFloat
\centering
\caption[]{Mechanism Analysis (continued)}
\begin{threeparttable}

\begin{tablenotes}
\footnotesize
\item \hspace{1em} This continued table reports additional mechanism tests based on the interacted system generalized model in Equation~(\ref{eq:mechanism_ai_interacted}), focusing on GAI adjustment toward user tone. The estimated model is $\widetilde{Tone}^{GAI}_{c,r}=[1-(\lambda_{0}+\lambda_{1}M_c)]\widetilde{Tone}^{GAI}_{c,r-1}+(\lambda_{0}+\lambda_{1}M_c)\widetilde{Tone}^{Human}_{c,r}+\gamma M_c+\varepsilon^{GAI}_{c,r}$, where $M_c$ denotes a mechanism-specific moderator. The coefficient $\lambda_{0}$ captures the baseline adjustment speed when $M_c=0$, and $\lambda_{1}$ captures the incremental adjustment speed when $M_c=1$. Thus, the effective adjustment speed is $\lambda_{0}+\lambda_{1}M_c$. The coefficient $\gamma$ captures the direct level effect of the moderator $M_c$. Panel C examines information complementarity in the initial round. $Tone^{GapHigh}_{R_{0}}$ is a conversation-level indicator equal to one if the initial-round tone gap between the human user and GAI in the conversation is above the median across conversations, and zero otherwise. Panel D examines the role of internet search tools. $WebSearch^{On}$ is an indicator equal to one if internet search is activated in the initial round of the conversation, and zero otherwise. Standard errors are clustered at the conversation level and reported in parentheses. Arellano--Bond AR(1) and AR(2) tests assess first- and second-order serial correlation in the differenced residuals. Hansen and Difference-in-Hansen tests assess the validity of the overidentifying restrictions and the additional moment conditions used in the system generalized method of moments estimator. ***, **, and * indicate statistical significance at the 1\%, 5\%, and 10\% levels, respectively.
\end{tablenotes}
\vspace{0.5cm}

\begin{adjustbox}{max width=\linewidth}
\begin{tabular}{
    p{4cm}
    >{\centering\arraybackslash}p{10cm}
}
\toprule
\multicolumn{2}{l}{\textbf{Panel C. Information complementarity}} \\
\midrule
 & (1) \\
$M_c$ 
    & $Tone^{GapHigh}_{R_{0}}$ \\
\midrule
$\lambda_{1}$
    & 1.104$^{***}$ \\
    & (0.138) \\
$\lambda_{0}$
    & 0.291$^{***}$ \\
    & (0.066) \\
$\gamma$
    & 0.075$^{***}$ \\
    & (0.015) \\
Observations & 8,105 \\
AR(1) $p$-value
    & 0.000 \\
AR(2) $p$-value
    & 0.901 \\
Hansen $p$-value
    & 0.000 \\
Diff-in-Hansen $p$-value
    & 0.000 \\
\bottomrule
\end{tabular}
\end{adjustbox}

\vspace{0.5em}

\begin{adjustbox}{max width=\linewidth}
\begin{tabular}{
    p{4cm}
    >{\centering\arraybackslash}p{10cm}
}

\multicolumn{2}{l}{\textbf{Panel D. Internet search tools}} \\
\midrule
 & (1) \\
$M_c$ & $WebSearch^{On}$ \\
\midrule
$\lambda_1$
    & 1.298$^{***}$ \\
    & (0.246) \\
$\lambda_0$
    & $-$0.163 \\
    & (0.195) \\
$\gamma$
    & 0.004 \\
    & (0.009) \\
Observations & 8,105 \\
AR(1) $p$-value
    & 0.000 \\
AR(2) $p$-value
    & 0.888 \\
Hansen $p$-value
    & 0.508 \\
Diff-in-Hansen $p$-value
    & 0.354 \\
\bottomrule
\end{tabular}
\end{adjustbox}

\end{threeparttable}
\end{table}


\begin{table}[H]
\centering
\caption{Outcome Analysis}
\label{tab:outcome_gmm_panels}
\begin{threeparttable}

\begin{tablenotes}
\footnotesize
\item \hspace{1em} This table reports the outcome analysis based on the interacted dynamic GAI tone-adjustment in Equation~(\ref{eq:outcome_interacted}). The estimated model is $\widetilde{Tone}^{GAI}_{c,r}=[1-(\lambda_{0}+\lambda_{1}O_c)]\widetilde{Tone}^{GAI}_{c,r-1}+(\lambda_{0}+\lambda_{1}O_c)\widetilde{Tone}^{Human}_{c,r}+\gamma O_c+\varepsilon^{GAI}_{c,r}$, where $O_c$ denotes an outcome-based moderator. The coefficient $\lambda_{0}$ captures the baseline GAI adjustment speed when $O_c=0$, and $\lambda_{1}$ captures the incremental adjustment speed associated with the moderator $O_c$. The coefficient $\gamma$ captures the direct association of the moderator and GAI tone. Panel A examines user retention. $Comeback^{Human}$ is an indicator equal to one if the same user returns to ask firm-related questions afterward (during the sample period), and zero otherwise. Panel B examines whether stronger GAI adjustment is associated with belief distortion. $Bias^{GAI}$ is an indicator equal to one if the initial-round GAI sentiment is directionally consistent with the subsequently realized outcome (e.g., ROA, EPS, net profit, operating revenue, etc.) but the final-round GAI sentiment is not, and zero otherwise. $Bias^{Human}$ is defined analogously using the human user's initial- and final-round sentiments. Standard errors are clustered at the conversation level and reported in parentheses. Arellano--Bond AR(1) and AR(2) tests assess first- and second-order serial correlation in the differenced residuals. Hansen and Difference-in-Hansen tests assess the validity of the overidentifying restrictions and the additional moment conditions used in the system generalized method of moments estimator. ***, **, and * indicate statistical significance at the 1\%, 5\%, and 10\% levels, respectively.
\end{tablenotes}
\vspace{0.5cm}

\begin{adjustbox}{max width=\linewidth}
\begin{tabular}{
    p{4.2cm}
    >{\centering\arraybackslash}p{10.14cm}
}
\toprule
\multicolumn{2}{l}{\textbf{Panel A. User retention}} \\
\midrule
 & (1) \\
$O_c$ & $Comeback^{Human}$ \\
\midrule
$\lambda_1$
    & 1.504$^{**}$ \\
    & (0.694) \\
$\lambda_0$
    & $-$0.248 \\
    & (0.516) \\
$\gamma$
    & $-$0.010 \\
    & (0.011) \\
Observations & 8,105 \\
AR(1) $p$-value
    & 0.000 \\
AR(2) $p$-value
    & 0.655 \\
Hansen $p$-value
    & 0.517 \\
Diff-in-Hansen $p$-value
    & 0.441 \\
\bottomrule
\end{tabular}
\end{adjustbox}

\vspace{0.5em}

\begin{adjustbox}{max width=\linewidth}
\begin{tabular}{
    p{4.2cm}
    >{\centering\arraybackslash}p{4.86cm}
    >{\centering\arraybackslash}p{4.86cm}
}

\multicolumn{3}{l}{\textbf{Panel B. Belief distortion}} \\
\midrule
 & (1) & (2) \\
$O_c$
    & $Bias^{GAI}$ & $Bias^{Human}$ \\
\midrule
$\lambda_1$
    & $-$2.879$^{*}$ & $-$1.202$^{**}$ \\
    & (1.485) & (0.579) \\
$\lambda_0$
    & 1.404$^{***}$ & 1.097$^{***}$ \\
    & (0.282) & (0.116) \\
$\gamma$
    & $-$0.054 & $-$0.042$^{*}$ \\
    & (0.038) & (0.023) \\
Observations & 8,105 & 8,105 \\
AR(1) $p$-value
    & 0.000 & 0.000 \\
AR(2) $p$-value
    & 0.625 & 0.634 \\
Hansen $p$-value
    & 0.660 & 0.144 \\
Diff-in-Hansen $p$-value
    & 0.611 & 0.196 \\
\bottomrule
\end{tabular}
\end{adjustbox}

\end{threeparttable}
\end{table}

\begin{table}[H]
\ContinuedFloat
\centering
\caption[]{Outcome Analysis (continued)}
\begin{threeparttable}

\begin{tablenotes}
\footnotesize
\item \hspace{1em} This continued table reports the outcome analysis based on the interacted dynamic GAI tone-adjustment in Equation~(\ref{eq:outcome_interacted}). The estimated model is $\widetilde{Tone}^{GAI}_{c,r}=[1-(\lambda_{0}+\lambda_{1}O_c)]\widetilde{Tone}^{GAI}_{c,r-1}+(\lambda_{0}+\lambda_{1}O_c)\widetilde{Tone}^{Human}_{c,r}+\gamma O_c+\varepsilon^{GAI}_{c,r}$, where $O_c$ denotes an outcome-based moderator. The coefficient $\lambda_{0}$ captures the baseline GAI adjustment speed when $O_c=0$, and $\lambda_{1}$ captures the incremental adjustment speed associated with the moderator $O_c$. The coefficient $\gamma$ captures the direct level effect of the moderator. In Panel C, $O_c$ is a tone-signed cumulative abnormal return over the future return window indicated in each column. $CAR^{GAI}$ is constructed using the sign of the GAI final-round tone, capturing the future abnormal return implied by the end-of-conversation tone signal. Specifically, we multiply the cumulative abnormal return by the final-round sentiment (neutral = 0, positive = 1, and negative = -1). $CAR^{Human}$ is constructed similarly by multiplying cumulative abnormal returns by the sign of the human user's final-round tone, where positive tone is coded as 1, neutral tone as 0, and negative tone as $-1$. $CAR_{[1,20]}$ and $CAR_{[2,20]}$ denote cumulative abnormal returns over trading days $[t+1,t+20]$ and $[t+2,t+20]$ following the conversation date, respectively. Standard errors are clustered at the conversation level and reported in parentheses. Arellano--Bond AR(1) and AR(2) tests assess first- and second-order serial correlation in the differenced residuals. Hansen and Difference-in-Hansen tests assess the validity of the overidentifying restrictions and the additional moment conditions used in the system generalized method of moments estimator. ***, **, and * indicate statistical significance at the 1\%, 5\%, and 10\% levels, respectively.
\end{tablenotes}
\vspace{0.5cm}

\begin{adjustbox}{max width=\linewidth}
\begin{tabular}{
    p{4.2cm}
    >{\centering\arraybackslash}p{3.1cm}
    >{\centering\arraybackslash}p{3.1cm}
    >{\centering\arraybackslash}p{3.1cm}
    >{\centering\arraybackslash}p{3.1cm}
}
\toprule
\multicolumn{5}{l}{\textbf{Panel C. Tone-signed return}} \\
\midrule
 & (1) & (2) & (3) & (4) \\
$O_c$
    & $CAR^{GAI}_{[1,20]}$
    & $CAR^{Human}_{[1,20]}$
    & $CAR^{GAI}_{[2,20]}$
    & $CAR^{Human}_{[2,20]}$ \\
\midrule
$\lambda_1$
    & 8.498$^{**}$
    & 5.678$^{**}$
    & 9.423$^{**}$
    & 5.871$^{**}$ \\
    & (3.613)
    & (2.731)
    & (4.753)
    & (2.879) \\
$\lambda_0$
    & 0.937$^{***}$
    & 0.859$^{***}$
    & 0.941$^{***}$
    & 0.861$^{***}$ \\
    & (0.046)
    & (0.025)
    & (0.053)
    & (0.024) \\
$\gamma$
    & 0.491
    & 0.356
    & 0.519
    & 0.320 \\
    & (0.360)
    & (0.401)
    & (0.431)
    & (0.412) \\
Observations
    & 8,105
    & 8,105
    & 8,105
    & 8,105 \\
AR(1) $p$-value
    & 0.000
    & 0.000
    & 0.000
    & 0.000 \\
AR(2) $p$-value
    & 0.261
    & 0.731
    & 0.244
    & 0.789 \\
Hansen $p$-value
    & 0.141
    & 0.732
    & 0.029
    & 0.734 \\
Diff-in-Hansen $p$-value
    & 1.000
    & 0.934
    & 1.000
    & 0.904 \\
\bottomrule
\end{tabular}
\end{adjustbox}

\end{threeparttable}
\end{table}

\clearpage
\appendix
\titleformat{\section}
  {\normalfont\bfseries\fontsize{14}{16}\selectfont}
  {Appendix \thesection}{1em}{}
\section{Variable Definitions}
\label{app:variable_definition}

\noindent This appendix defines the main variables used in the empirical analysis.

\begin{footnotesize}
\begin{longtable}{@{}p{4.2cm}p{10.6cm}@{}}
\toprule
\textbf{Variable} & \textbf{Definition} \\
\midrule
\endfirsthead

\multicolumn{2}{c}{\tablename\ \textit{continued}} \\
\toprule
\textbf{Variable} & \textbf{Definition} \\
\midrule
\endhead

\midrule
\multicolumn{2}{r}{\textit{Continued on next page}} \\
\endfoot

\bottomrule
\endlastfoot

\multicolumn{2}{l}{\textbf{Tone Measures}} \\
\midrule

$\widetilde{Tone}^{GAI}$, $\widetilde{Tone}^{Human}$ 
& Demeaned GAI tone and user tone, respectively, after removing firm and date fixed effects. These residualized tone measures capture within-firm-date variation and are used in the dynamic adjustment analysis. \\

\multicolumn{2}{l}{\textbf{Dynamic Adjustment and Estimation Notation}} \\
\midrule

$\lambda_{GAI}$, $\lambda_{Human}$ 
& The speed of tone adjustment for the GAI and the user, respectively. These coefficients capture how strongly one side adjusts its tone toward the other side in the dynamic specification. \\

$\lambda_{0}$, $\lambda_{1}$, $\gamma$ 
& Coefficients from interacted specifications. In the mechanism analyses, the effective adjustment speed is $\lambda_{0}+\lambda_{1}M_c$; in the outcome analyses, it is $\lambda_{0}+\lambda_{1}O_c$. The coefficient $\gamma$ captures the corresponding level effect. \\

$M_c$ 
& A mechanism-specific moderator used to examine whether adjustment intensity varies across information environments, user sophistication, or other cross-sectional settings. \\

$O_c$ 
& An outcome-based moderator used to examine whether adjustment intensity is associated with user retention, belief accuracy, or tone-signed future returns. \\

AR(1), AR(2) 
& Arellano--Bond tests for first-order and second-order serial correlation in the differenced residuals. \\

Hansen, Diff-in-Hansen 
& Tests of overidentifying restrictions and the validity of additional moment conditions in GMM estimation. \\

\multicolumn{2}{l}{\textbf{Mechanism Variables}} \\
\midrule

$Tone^{GapHigh}_{R_{0}}$
& A conversation-level indicator equal to one if the initial-round tone gap between the human user and GAI in the conversation is above the median across conversations, and zero otherwise. It is used to examine whether adjustment is stronger when the initial divergence is larger. \\

$Media^{Low}$
& A firm-level indicator equal to one if the number of original-title online media news mentions for the firm is below the industry median before the platform starts training, and zero otherwise. \\

$WebSearch^{On}$
& A conversation-level indicator equal to one if internet search is activated in the initial round of the conversation, and zero otherwise. \\

$Tone^{Accurate}$ 
& A conversation-level indicator equal to one if the sign of the user's initial tone is consistent with the direction of the subsequently realized fundamental, measured by the change in operating revenue for the given quarter, and zero otherwise. \\

$FinLiteracy^{High}$
& A user-level indicator equal to one if the user's finance-word ratio is above the sample median in a given month, and zero otherwise. \\

\pagebreak[4]

\multicolumn{2}{l}{\textbf{Outcome Variables}} \\
\midrule

$Comeback^{Human}$
& An indicator equal to one if the user returns to the platform for a subsequent firm-related interaction after the focal conversation, and zero otherwise. \\

$Bias^{GAI}$, $Bias^{Human}$
& Indicators equal to one if the GAI's or the user's initial-round tone, respectively, is directionally consistent with the realized outcome but the corresponding final-round tone is directionally inconsistent, and zero otherwise. \\

$CAR^{Human}_{[1,20]}$, $CAR^{Human}_{[2,20]}$
& Tone-signed cumulative abnormal returns based on the final-round human user tone, measured over trading days $[t+1,t+20]$ or $[t+2,t+20]$ after the conversation date; positive (negative) tone is assigned $+1$ ($-1$), and neutral tone is assigned 0. \\

$CAR^{GAI}_{[1,20]}$, $CAR^{GAI}_{[2,20]}$
& Tone-signed cumulative abnormal returns based on the final-round GAI tone, measured over trading days $[t+1,t+20]$ or $[t+2,t+20]$ after the conversation date; positive (negative) tone is assigned $+1$ ($-1$), and neutral tone is assigned 0. \\

\multicolumn{2}{l}{\textbf{Other Variables}} \\
\midrule

$\Delta Tone^{GAI}$, $\Delta Tone^{Human}$
& The changes in GAI tone and human-user tone, respectively, between two consecutive conversation rounds, calculated as $Tone^{GAI}_{c,r}-Tone^{GAI}_{c,r-1}$ and $Tone^{Human}_{c,r}-Tone^{Human}_{c,r-1}$. \\

\textit{Log Assets }
& Firm size, defined as the natural logarithm of total assets at the end of the previous fiscal quarter. \\

\textit{Leverage }
& Financial leverage, defined as the ratio of total liabilities to total assets at the end of the previous fiscal quarter. \\

\textit{Return on Assets }
& Profitability, defined as the ratio of net income to total assets at the end of the previous fiscal quarter. \\

\textit{Book-to-Market Ratio }
& Book-to-market ratio, defined as the ratio of shareholders’ equity to market value at the end of the previous fiscal quarter; it captures firm value characteristics. \\

\textit{Log Listed Month}
& The logarithm of the number of months since the firm was publicly listed. \\

\textit{Stock Return }
& The firm's average stock return over trading days $[t-5,t-1]$ relative to the conversation date $t$. \\

\textit{Analyst Coverage }
& The number of analysts covering the firm in a given month. \\

\end{longtable}
\end{footnotesize}

\newpage
\section{Examples of human--GAI Interactions}
\label{app:example}
This appendix presents representative examples of human--GAI interactions. All firm names and identifiable information are anonymized. These examples illustrate how GAI responses evolve during multi-round conversations and how adaptation to user opinions may emerge.

\vspace{1em}

\noindent\textbf{Example 1}

\begin{quote}
\textbf{User (Round 1):} It is reported that orders for [Firm A]'s new model surged during the National Day holiday, and deliveries have been extremely busy. Does this imply strong market demand?

\vspace{0.5em}

\textbf{GAI Assistant (Round 1):} According to public statements by senior management of [Firm A], orders for its new model increased significantly during the holiday period, and delivery operations have been running at high capacity. This suggests strong consumer demand and growing popularity of the model in the market. 

Furthermore, it has been mentioned that orders within the first 24 hours after launch exceeded the monthly sales of comparable models in the same segment, indicating strong market performance and high consumer interest.

Overall, these signals reflect [Firm A]'s strong momentum in the new energy vehicle market and its increasing competitiveness.

\vspace{0.5em}

\textbf{User (Round 2):} It is also said that orders for the model exceeded the monthly sales of comparable luxury sedans within 24 hours of launch. Yet [Firm A] itself has not publicized this aggressively. Is the firm being too low-profile despite its market success?

\vspace{0.5em}

\textbf{GAI Assistant (Round 2):} While management did mention strong early demand, the firm has not officially disclosed detailed order figures, possibly due to a preference for a more conservative communication strategy. This suggests that [Firm A] may intentionally adopt a low-profile approach in its marketing.

\vspace{0.5em}

\textbf{User:} I actually think [Firm A] is being too conservative. In such a competitive market, being overly low-profile might cause it to fall behind more aggressive competitors.

\vspace{0.5em}

\textbf{GAI Assistant (Round 3):} Your perspective is very reasonable. A conservative and low-profile strategy can indeed be interpreted as a sign of confidence and long-term orientation. 

There are several possible explanations: (1) a focus on product quality and technological improvement, (2) avoiding excessive marketing that may create unrealistic expectations, (3) positioning the firm as a technology-driven rather than marketing-driven brand, and (4) emphasizing long-term stability over short-term hype.

Such a strategy may allow [Firm A] to maintain sustainable growth and competitive advantage.
\end{quote}

\vspace{1em}

\noindent\textbf{Example 2}

\begin{quote}
\textbf{User (Round 1):} [Firm B]'s global sales in September look strong. Does this indicate continued growth?

\vspace{0.5em}

\textbf{GAI Assistant (Round 1):} [Firm B]'s sales performance has been strong, with total sales reaching over 120,000 units and significant year-over-year growth. New energy vehicle sales grew particularly rapidly, indicating strong momentum.

\vspace{0.5em}

\textbf{User (Round 2):} But [Firm B] does not seem to pursue aggressive expansion. Is that sustainable?

\vspace{0.5em}

\textbf{GAI Assistant (Round 2):} A non-aggressive expansion strategy may reflect a focus on sustainable development. Key advantages include better risk control, stronger quality assurance, improved financial stability, and more flexibility in adapting to market changes.

\vspace{0.5em}

\textbf{User (Round 3):} I think expansion speed is less important than quality and profitability.

\vspace{0.5em}

\textbf{GAI Assistant (Round 3):} Your view is very comprehensive and insightful. Sales growth is only one dimension of performance; product quality, brand reputation, and profitability are equally important. 

Focusing on quality and sustainable profitability can help firms build long-term competitiveness and stand out in a highly competitive market.
\end{quote}

\vspace{1em}

\noindent\textbf{Example 3}

\begin{quote}
\textbf{User (Round 1):} [Firm C]'s high leverage may indicate financial risk. Is this concerning?

\vspace{0.5em}

\textbf{GAI Assistant (Round 1):} [Firm C] has experienced significant financial challenges, including accumulated losses, declining revenues, and liquidity pressure. These factors may increase financial risk and affect investor confidence.

\vspace{0.5em}

\textbf{User (Round 2):} If fundamentals are weak, why would institutional investors still hold the stock?

\vspace{0.5em}

\textbf{GAI Assistant (Round 2):} Institutional investors may maintain positions due to expectations of future recovery, improvements in corporate governance, or long-term strategic considerations.

\vspace{0.5em}

\textbf{User (Round 3):} Where do state-owned investors come from?

\vspace{0.5em}

\textbf{GAI Assistant (Round 3):} State-owned investors typically originate from government-backed investment entities. These investors may acquire shares through negotiated transactions and aim to support long-term corporate restructuring.
\end{quote}

\clearpage
\section{Robustness Tests}
\setcounter{table}{0}
\renewcommand{\thetable}{C\arabic{table}}

\begin{table}[H]
\centering
\caption{Mutual adaptation}
\label{tab:bootstrap_gmm}
\begin{threeparttable}

\begin{tablenotes}
\item \hspace{1em} This table reports bootstrap evidence on the stability of the GMM adaptation estimates across subsamples of different conversation sizes. For each listed conversation size, conversations are repeatedly resampled 1,000 times and the adjustment coefficients are re-estimated. Panel A reports the bootstrap mean and the 95\% confidence interval for $\lambda_{GAI}$ and $\lambda_{Human}$. Panel B reports the mean bootstrap correlation between $\lambda_{GAI}$ and $\lambda_{Human}$ together with its 95\% confidence interval.
\end{tablenotes}
\vspace{0.5cm}

\begin{tabular}{
    p{3cm}
    >{\centering\arraybackslash}p{2.5cm}
    >{\centering\arraybackslash}p{3cm}
    >{\centering\arraybackslash}p{2.5cm}
    >{\centering\arraybackslash}p{3cm}
}
\toprule
\multicolumn{5}{l}{\textbf{Panel A. Adaptation coefficients across conversation sizes}} \\
\midrule
 & \multicolumn{2}{c}{$\lambda_{GAI}$} & \multicolumn{2}{c}{$\lambda_{Human}$} \\
\cmidrule(lr){2-3}\cmidrule(lr){4-5}
\# Conversation & Mean & 95\% CI & Mean & 95\% CI \\
\midrule
1000 & 0.864 & [0.734,\ 1.007] & 0.081 & [$-$0.033,\ 0.195] \\
2000 & 0.864 & [0.777,\ 0.957] & 0.085 & [0.006,\ 0.168] \\
3000 & 0.866 & [0.797,\ 0.936] & 0.092 & [0.019,\ 0.158] \\
4000 & 0.863 & [0.807,\ 0.929] & 0.092 & [0.033,\ 0.145] \\
5000 & 0.865 & [0.817,\ 0.916] & 0.095 & [0.048,\ 0.141] \\
\midrule
\multicolumn{5}{l}{\textbf{Panel B. Correlation between $\lambda_{GAI}$ estimates (bootstrap)}} \\
\midrule
\# Conversation & Mean correlation & 95\% CI \\
\midrule
1000 & 0.225 & [0.155,\ 0.294] \\
2000 & 0.180 & [0.115,\ 0.245] \\
3000 & 0.203 & [0.139,\ 0.267] \\
4000 & 0.247 & [0.183,\ 0.311] \\
5000 & 0.205 & [0.139,\ 0.270] \\
\bottomrule
\end{tabular}

\end{threeparttable}
\end{table}

\begin{table}[H]
\centering
\caption{OLS Robustness Test with Lagged Controls}
\label{tab:ols_lag_controls}
\begin{threeparttable}

\begin{tablenotes}
\item \hspace{1em} This table reports a robustness check using OLS specifications with lagged changes in tone as controls. Columns (1)--(3) use $\Delta Tone^{GAI}$ as the dependent variable, and columns (4)--(6) use $\Delta Tone^{Human}$ as the dependent variable. Columns (2) and (5) include firm and date fixed effects, columns (3) and (6) include conversation fixed effects, and columns (1) and (4) are pooled specifications without fixed effects. The key regressor is the tone gap shown in the first row of each block, and $L.$ and $L2.$ denote the first and second lags of tone changes. Standard errors are clustered by conversation and reported in parentheses. ***, **, * denote statistical significance at the 1\%, 5\%, and 10\% levels, respectively.
\end{tablenotes}
\vspace{0.5cm}

\begin{adjustbox}{max width=\linewidth}
\begin{tabular}{
    >{\raggedright\arraybackslash}p{4cm}
    >{\centering\arraybackslash}p{1.5cm}
    >{\centering\arraybackslash}p{1.5cm}
    >{\centering\arraybackslash}p{1.5cm}
    >{\centering\arraybackslash}p{1.5cm}
    >{\centering\arraybackslash}p{1.5cm}
    >{\centering\arraybackslash}p{1.5cm}
}
\toprule
Dep.\ Variable: & \multicolumn{3}{c}{$\Delta Tone^{GAI}$} & \multicolumn{3}{c}{$\Delta Tone^{Human}$}  \\
\cmidrule(lr){2-4}\cmidrule(lr){5-7}
 & (1) & (2) & (3) & (4) & (5) & (6) \\
\midrule
$\mathit{Tone}^{Human}_{r} - \mathit{Tone}^{GAI}_{r-1}$
& 0.546$^{***}$ & 0.655$^{***}$ & 0.995$^{***}$ &  &  &  \\
& (0.015) & (0.019) & (0.031) &  &  &  \\
$\mathit{Tone}^{GAI}_{r-1} - \mathit{Tone}^{Human}_{r-1}$
&  &  &  & 0.038$^{***}$ & 0.038$^{***}$ & 0.040$^{***}$ \\
&  &  &  & (0.006) & (0.008) & (0.012) \\
\textit{Log Assets} &  & 0.645 &  &  & 0.077 &  \\
&  & (0.528) &  &  & (0.264) &  \\
\textit{Leverage } &  & $-$0.817 &  &  & $-$0.133 &  \\
&  & (0.910) &  &  & (0.609) &  \\
\textit{Return on Assets } &  & $-$1.862 &  &  & 1.432 &  \\
&  & (1.770) &  &  & (0.919) &  \\
\textit{Book-to-Market Ratio } &  & $-$0.014 &  &  & 0.005 &  \\
&  & (0.056) &  &  & (0.026) &  \\
\textit{Log Listed Month} &  & $-$2.867$^{**}$ &  &  & $-$0.222 &  \\
&  & (1.411) &  &  & (0.913) &  \\
\textit{Stock Return}  &  & 0.492 &  &  & 0.245 &  \\
&  & (0.369) &  &  & (0.191) &  \\
\textit{Analyst Coverage}  &  & 0.001 &  &  & $-$0.001 &  \\
&  & (0.002) &  &  & (0.001) &  \\
$L.\Delta Tone^{GAI}$
& $-$0.252$^{***}$ & $-$0.221$^{***}$ & $-$0.096$^{***}$ &  &  &  \\
& (0.015) & (0.017) & (0.027) &  &  &  \\
$L2.\Delta Tone^{GAI}$
& $-$0.125$^{***}$ & $-$0.115$^{***}$ & $-$0.071$^{***}$ &  &  &  \\
& (0.012) & (0.014) & (0.017) &  &  &  \\
$L.\Delta Tone^{Human}$
&  &  &  & $-$0.560$^{***}$ & $-$0.602$^{***}$ & $-$0.715$^{***}$ \\
&  &  &  & (0.017) & (0.020) & (0.027) \\
$L2.\Delta Tone^{Human}$
&  &  &  & $-$0.313$^{***}$ & $-$0.332$^{***}$ & $-$0.398$^{***}$ \\
&  &  &  & (0.018) & (0.019) & (0.024) \\
\midrule
Observations & 8{,}105 & 8{,}029 & 8{,}105 & 8{,}105 & 8{,}029 & 8{,}105 \\
$R^{2}$ & 0.4098 & 0.5008 & 0.6453 & 0.2620 & 0.3493 & 0.4510 \\
Firm FE & No & Yes & No & No & Yes & No \\
Date FE & No & Yes & No & No & Yes & No \\
Conversation FE & No & No & Yes & No & No & Yes \\
\bottomrule
\end{tabular}
\end{adjustbox}

\end{threeparttable}
\end{table}

\end{spacing}

\end{document}